%% file: main.tex
\documentclass[letterpaper,journal]{IEEEtran}
\usepackage{amsmath,amssymb}
\usepackage{times}
\usepackage[T1]{fontenc}
\DeclareFontShape{T1}{ptm}{m}{scit}{<-> ssub * ptm/m/sc}{}
\usepackage{graphicx,booktabs,multirow,array,makecell}
\usepackage[linesnumbered,ruled,vlined]{algorithm2e}
\usepackage{enumitem}
\usepackage{microtype}
\usepackage{placeins}
\usepackage{tikz}
\usepackage{cite}
\usepackage[colorlinks=true,allcolors=blue]{hyperref}
\setlist{nosep,leftmargin=1.2em}
\setlist[itemize]{leftmargin=1.8em,labelsep=0.5em,itemindent=0pt,topsep=3pt,itemsep=2pt,parsep=0pt,partopsep=0pt}
\setcellgapes{0.9pt}
\makegapedcells
\newcommand{\sys}{\textsc{Interlace}}
\DeclareRobustCommand{\circled}[1]{\tikz[baseline=(c.base)]\node[circle,fill=black,text=white,inner sep=0.5pt,minimum size=1.15em,font=\scriptsize\bfseries](c){#1};}
\newcommand{\para}[1]{\smallskip\noindent\textbf{#1}\hspace{0.4em}}
\hypersetup{pdftitle={Interlace: Reclaiming Host KV Cache for LLM Agent Workflows},pdfauthor={Hailiang Zhao, Wenzhuo Qian, Yufei Wang, Xinkui Zhao, Xin Du, Jianwei Yin, Shuiguang Deng}}
\title{Interlace: Reclaiming Host KV Cache\\ for LLM Agent Workflows}
\input{authors}

\AtBeginDocument{\setlength{\baselineskip}{12pt plus 0.26pt}\fontdimen2\font=3.35pt\fontdimen3\font=1.45pt\fontdimen4\font=1.15pt}
\begin{document}
\bstctlcite{IEEEexample:BSTcontrol}
\maketitle
\input{sections/abstract}


\input{sections/introduction}
\input{sections/background}
\input{sections/overview}
\input{sections/design}
\input{sections/implementation}
\input{sections/evaluation}
\input{sections/discussion}
\input{sections/related}
\input{sections/conclusion}

\FloatBarrier
\bibliographystyle{IEEEtran}
\bibliography{references}

\FloatBarrier
\setcounter{topnumber}{5}
\setcounter{dbltopnumber}{3}
\setcounter{totalnumber}{7}
\renewcommand{\topfraction}{0.91}
\renewcommand{\dbltopfraction}{0.95}
\renewcommand{\textfraction}{0.06}
\renewcommand{\floatpagefraction}{0.62}
\setlength{\textfloatsep}{7pt plus 2pt minus 2pt}
\setlength{\dbltextfloatsep}{7pt plus 2pt minus 2pt}
\setcounter{figure}{0}
\setcounter{table}{0}
\renewcommand{\thefigure}{A\arabic{figure}}
\renewcommand{\thetable}{A\arabic{table}}
\renewcommand{\theHfigure}{appendix.\arabic{figure}}
\renewcommand{\theHtable}{appendix.\arabic{table}}
\appendices
\input{sections/appendix}
\end{document}

%% file: authors.tex
\author{Hailiang Zhao, Wenzhuo Qian, Yufei Wang, Xinkui Zhao,
Xin Du, Jianwei Yin, and Shuiguang Deng%
\thanks{H. Zhao, X. Zhao, and X. Du are with the School of Software Technology,
Zhejiang University, Ningbo 315048, China (e-mail: hliangzhao@zju.edu.cn;
zhaoxinkui@zju.edu.cn; xindu@zju.edu.cn).}%
\thanks{W. Qian, Y. Wang, J. Yin, and S. Deng are with the College of Computer
Science and Technology, Zhejiang University, Hangzhou 310027, China (e-mail:
qwz@zju.edu.cn; yufei\_wang@zju.edu.cn; zjuyjw@zju.edu.cn; dengsg@zju.edu.cn).}%
}

%% file: sections/abstract.tex
\begin{abstract}
Tool-calling agents keep large private KV histories alive across tool waits. A host cache can hold these histories through the waits, but caches decide what to keep from recency or reuse counts, and a paused workflow looks identical to a finished one. We show that the missing signal is an event, not a prediction: the caller knows when it stops calling. We present \sys{}, a workflow lifetime interface and system that publishes an immutable whole-page source for each generation, reclaims the source only when no observed owner or in-flight copy remains, and restores exactly the device extents that a return lacks. Its reclamation rule respects co-owners and outstanding copies and composes with existing cache policies. In a C550 service with 12.58\,GiB of device KV and 16\,GiB of host KV, \sys{} serves all 48 workflows in each order on time at a mean of 19.3\,s, where vLLM APC and stock LMCache serve four at 112.2 and 125.1\,s. Adding only the completion rule to LMCache raises full initial-history availability at host lookup from 11 to 96 of 96 returns per order and timely attainment from 4 to 48. Fast restoration is an independent requirement; device coverage, host capacity, and cold-call headroom determine where the rule pays, and the same interface transfers to an Ascend NPU, an H20 GPU, and an AMD GPU.
\end{abstract}

%% file: sections/introduction.tex
\section{Introduction}
\label{sec:intro}

Tool-calling agents turn a serving engine into a workflow engine. A workflow, i.e., a sequence of model calls separated by tool waits, reuses one private KV history across its calls: it starts with an initial call that carries a long private prompt, pauses while a tool runs, and returns with the tool's output appended. These histories are large and idle for a long time. In TraceLab's 357,161 calls, 32.08\% combine an input of at least 16K tokens with an append of at most 512 tokens, and recorded tool waits reach 180\,s at P99~\cite{tracelab}. A 32K-token history occupies 4.5\,GiB in Qwen3-8B, more than a third of the 12.58\,GiB device pool of our serving node. Serving a return from a host copy avoids most of that cost: on C550, generating the same 16 tokens takes 0.52\,s from an existing host copy and 4.55\,s after recomputation.

Host memory is therefore the natural storage tier for agent histories. It is an order of magnitude larger than device memory, and a retained history avoids the prefill a return would otherwise recompute. The obstacle is not capacity but time: which histories should a host cache keep, and when may it let them go? Recency-based caches answer this question with the wrong signal. A workflow's history is least recently used exactly when the history matters, during the tool wait, and the cache only sees the next access after the return.

\begin{figure*}[t]
\centering\includegraphics[width=\textwidth]{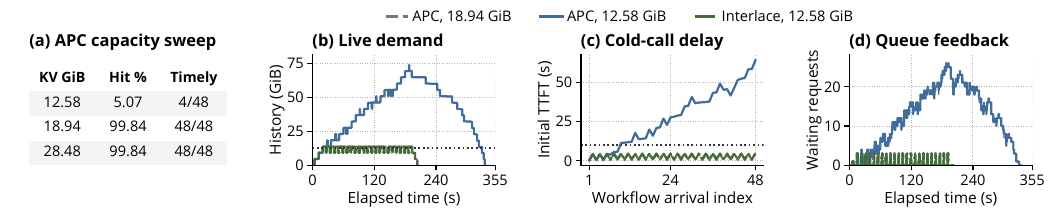}
\caption{One capacity deficit feeds back into demand: coverage collapses, the queue grows, and cold calls miss. C550 device-capacity intervention. (a) Return coverage and timely workflows under identical offers. (b) Logical demand from unfinished workflows. (c) Initial-call TTFT and its 10\,s bound. (d) Engine queue depth. Panels (b) to (d) compare 18.94 and 12.58\,GiB device KV in both orders.}
\label{fig:feedback}\end{figure*}

A miss on a return is also not a local event. The replayed prefill occupies the shared engine, delaying every workflow in the queue, and delayed workflows stay live longer, so logical demand outgrows the capacity that was adequate at low load. Figure~\ref{fig:feedback} shows the feedback loop on one C550. Reducing device KV from 18.94 to 12.58\,GiB cuts return coverage from 99.84\% to 5.07\% (a); initial-call TTFT rises from 2.2 to 27.5\,s (c) as requests accumulate; peak logical demand reaches 73.8\,GiB (b); and the queue depth (d) carries the delay to unrelated calls. A cache that avoids this replay changes the service tail, not just the hit rate.

The information needed to break this loop is available without prediction. The caller knows when a workflow stops calling, and a workflow's private history is owned by that caller alone. We treat workflow completion as an \emph{ownership event}: a host cache may reclaim a private source at the observed end, provided that no other observed owner and no in-flight copy still reference it. This inverts the caching problem from predicting the next access to observing the last one. Three questions follow for a working system. What exactly should be published, and how can it remain safe while copies are asynchronous? How should a return be served, given that the device cache may already hold part of the history? How should reclamation interact with shared prefixes, concurrent readers, and a bounded host arena?

We build \sys{} around four design decisions. It publishes immutable whole pages of an initial history as a private source, so that a manifest identifies exactly what a return restores. It restores only the suffix that the device cache lacks, using whole-range loads for full-graph execution or a layerwise variant that overlaps transfer with compute. It reclaims a source only when the ended workflow's keys have no remaining owner or copy, using the cache's own object map at a serialized boundary. And it admits sources into a bounded arena from observed live demand, with a selective trigger and a partial-source variant for tight budgets.

We evaluate \sys{} with matched-work comparisons: each pair runs on one node with verified slots, identical offers, and reversed system order, and the weaker order bounds every claim. In a C550 service with 12.58\,GiB of device KV and 16\,GiB of host KV, \sys{} serves all 48 workflows on time in each order at a mean of 19.3\,s and a P95 of 22.1\,s, where vLLM's automatic prefix cache (APC), native CPU offload, and stock LMCache serve four workflows at 112.2, 110.2, and 125.1\,s. A device lease, the strongest control, reaches 5/48. The gain is causal: on the same LMCache data path, adding only the completion rule raises attainment from 4/48 to 48/48 and lowers the mean from 125.0 to 19.5\,s, while the stock allocator's own query explains none of it. The gain is also structural: the peak waiting queue falls from 28 to 4, and initial calls that never had a history of their own see readiness-to-first-text fall from 28.4\,s to 1.10\,s because the engine replays less prefill for everyone.

Retention alone is not enough. On a second C550, we cross the completion rule with two restore paths at the same capacities. Per-layer restores finish only three complete 32K restores per order and leave every configuration at 4/48; pinned-chunk restores finish 42 and, combined with retirement, serve 48/48 with 1.46 million restored tokens per order. The rule then transfers beyond the primary stack: to Qwen3-14B on an Ascend NPU with a slower host backend, to public wait traces, to an H20 GPU, and to an AMD GPU with released TokenCake and KVFlow baselines. These experiments also delimit the regime: when the device already covers returns, when the host cannot hold the live set, or when cold calls consume the budget, completion cannot change the service outcome, and the rule adds only backup cost.

Our main contributions are as follows.
\begin{itemize}
\item We establish workflow completion as an ownership event for host KV and define a reclamation rule that respects co-owners and in-flight copies, together with a restore rule that fills only the device extents that a return lacks.
\item We build \sys{}, a vLLM connector that publishes complete private sources and restores missing extents, and port the same rule into two LMCache backends, including a pinned-chunk restore path.
\item We quantify when completion changes service through matched-work comparisons on two C550 nodes and five further systems across three accelerator vendors, and identify the three conditions under which host retention pays.
\end{itemize}

The organization of this paper is as follows. Section~\ref{sec:bg} explains why a miss becomes a service problem, Section~\ref{sec:overview} defines the workflow lifetime interface, Section~\ref{sec:design} presents the design, Section~\ref{sec:impl} describes the implementation, Section~\ref{sec:eval} reports the evaluation, Section~\ref{sec:discussion} discusses deployment guidance, Section~\ref{sec:related} reviews related work, and Section~\ref{sec:conclusion} concludes.

%% file: sections/background.tex
\section{Background and Motivation}
\label{sec:bg}

\subsection{Workflow histories are long-lived and private}
\label{sec:bg-workflow}

A tool-calling workflow starts with an \emph{initial call}, runs a tool, and submits a \emph{return} that appends the tool output and the tokens generated so far. The initial history dominates the KV footprint and stays unchanged across returns; later calls only append. TraceLab shows how common this shape is: 32.08\% of its 357,161 calls pair an input of at least 16K tokens with an append of at most 512 tokens, and tool waits reach 180\,s at P99~\cite{tracelab}. A serving cache therefore sees a large private object that is accessed in bursts and is idle in between.

Reusing that object avoids most of the dense computation. In a prepared Qwen3-8B continuation on C550, generating the same 16 tokens takes 0.35\,s from a device hit, 0.52\,s from an existing host copy, and 4.55\,s after recomputation. At 16K tokens the times are 0.28, 0.37, and 1.86\,s. These numbers start with the history prepared in the designated tier and isolate the recomputation that a miss adds; service timing also includes making the copy, running the tools, and queueing behind other requests.

Host memory is the tier that matches the object. A single 32K-token history occupies 4.5\,GiB in BF16 Qwen3-8B, while our narrow device pool holds 91,616 tokens, or 12.58\,GiB. An HBM-backed server has far more host memory than device memory, and a host copy of an idle history costs only a page in a pinned arena. The question is not whether host memory can hold the histories, but which histories it should hold at any moment.

\subsection{A miss on a return is a service event}
\label{sec:bg-thrash}

A miss on a return does more than repeat work for one call. The replayed prefill occupies the shared engine and delays every workflow in the queue; because those workflows then stay live longer, their private histories overlap for longer, and logical demand rises above the capacity that sufficed at low load. To track this effect we sum the initial-history sizes $b_i$ of workflows from arrival $a_i$ to retirement $r_i$:
\[
L(t)=\sum_{i:\,a_i\leq t<r_i} b_i,\qquad W=\max_t L_{\mathrm{resident}}(t).
\]
$L(t)$ is logical demand, including queued workflows and excluding appended KV and runtime buffers. The reference $W$ sizes the cohort's live initial histories under low contention, when almost all returning prefixes hit on device~\cite{workingset,thrashing}. A delayed completion extends the interval $[a_i,r_i)$ and raises the peak without changing any offered prompt, which is why a run that already misses records a larger peak than a resident run with identical work.

The measurement in Figure~\ref{fig:feedback} makes the loop concrete. At 18.94\,GiB of device KV, the resident run has $W=13.92$\,GiB and vLLM's automatic prefix cache (APC) covers 99.84\% of returning tokens from the device. With a 12.58\,GiB pool, the reference demand exceeds capacity by 11\%. Coverage falls to 5.07\%, initial-call mean time to first text (TTFT) rises from 2.2 to 27.5\,s, and peak logical demand reaches 73.8\,GiB, because queued workflows add demand before they allocate device KV. Lowering the arrival rate from 0.25 to 0.1875 workflows/s at the same 12.58\,GiB restores 99.84\% coverage. A small capacity deficit is amplified by the engine's own queueing, and the fix is to stop replaying prefills that the cache could have kept.

\subsection{Existing signals are ill-timed}
\label{sec:bg-host}

A host cache can absorb these misses, and providing enough memory is a valid strategy. An independent C550 configuration with 112\,GiB of host KV serves all 48 workflows on time, and its cohort produces about 111.3\,GiB of initial-history copies. For a long-running service the relevant budget is the concurrent resident set, not the bytes produced since startup. Yet even at 16\,GiB, enough to hold the 13.92\,GiB reference set, stock LMCache makes only four workflows timely per order. In 30 of 48 forward final calls and 27 reverse final calls, another workflow is waiting on a tool and will return, and final-call and tool-interval timestamps identify those overlaps.

The failure is one of timing. Recency records an access at completion, precisely when a private history stops being useful, and then records silence for the whole tool wait. A cache that reasons from recency therefore keeps the wrong object: it retains recently finished histories while the paused, still-useful histories look cold. Reuse counts and frequencies have the same bias, because they accumulate during the active phases and say nothing about whether a workflow is paused or finished. What the cache lacks is not a better predictor of the next access but an observation of the last one: the caller knows when its workflow stops calling, and that event identifies the exact private state whose owner has gone away.

This observation motivates the interface in Section~\ref{sec:overview}. Rather than asking a cache to predict when a paused workflow will return, we let the caller close a generation when it stops issuing calls, and we let the cache reclaim the generation's private storage subject to the ownership and copy conditions in Section~\ref{sec:design}. The interface is small: a workflow key, a generation, a private source published as whole pages, and an end event at a serialized boundary. The rest of the cache policy remains where it is.

%% file: sections/overview.tex
\section{The Workflow Lifetime Interface}
\label{sec:overview}

\begin{figure*}[t]
\centering\includegraphics[width=\textwidth]{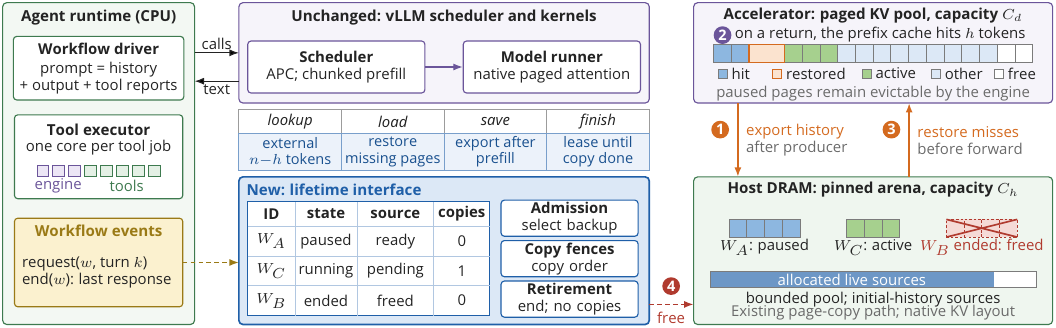}
\caption{Workflow ownership crosses the runtime, engine hooks, and cache tiers, and completion closes it. The runtime supplies a workflow identity and completion. \circled{1}~Export whole initial-history pages to pinned host memory. \circled{2}~Read the APC match $h$. \circled{3}~Fill the missing pages before execution. \circled{4}~Close the source and release slots after copies drain. Page counts are schematic.}
\label{fig:architecture}
\end{figure*}

The interface has three elements. A \emph{workflow key} plus a \emph{source generation} identifies one private history; a caller that starts a new history for the same workflow opens a new generation, so an earlier manifest cannot match it. An \emph{end event} states that the caller has stopped issuing calls for that generation. The end event is the only new control message on the request path, and it is sent after the final response, so it carries no model work.

A \emph{source} holds immutable whole pages of the initial history in the native KV layout. Immutability is what lets a manifest state exactly what a return will restore: the extent, layout, and digest of the source are fixed at publication, and a return either matches the manifest or falls back to ordinary prefill. The workflow key and the observed prompt determine which source a return may use.

Figure~\ref{fig:architecture} follows one lifetime across the cache. The connector exports completed initial-history pages to a pinned host arena (\circled{1}). On a return, APC matches the device prefix and the connector reports the additional host match (\circled{2}); the scheduler binds the missing destination pages and the worker fills them before the forward pass (\circled{3}). The end event closes the source, and outstanding copies govern when its storage becomes reusable (\circled{4}). The same message can relinquish a claim on shared chunks in a content-addressed cache.

The interface separates \emph{ownership} from \emph{policy}. It tells a cache when a private object has no owner left; it does not choose which objects to admit, how much memory to reserve, or how to schedule restores. A cache keeps those decisions and combines them with its own recency, frequency, or prefetch rules. This split matters for adoption: the end event is available from the application driver, and no cache algorithm needs to model future tool behavior.

The interface also states its obligations. A cache may reclaim a source only after the end event and only when no other observed owner and no in-flight copy references it (Section~\ref{sec:retire}). A source must be published atomically, so a return cannot observe a partially written history. A caller that closes a generation early can still run its later calls by prefilling normally. These obligations are small enough to implement in a serving engine, and they are sufficient to make completion a sound reclamation signal rather than a hint.

%% file: sections/design.tex
\section{Design}
\label{sec:design}

\subsection{Publishing a complete source}
\label{sec:sources}

A source holds immutable whole pages of an initial history in the native KV layout, selected by the workflow key and generation. Page alignment matches the engine's allocation unit, and a digest plus a registered pool layout bind the source to one request. The copy follows the prefill writes, with a stream dependency for asynchronous export, and the worker publishes the manifest atomically only after the whole copy completes. A return that arrives before publication uses APC and ordinary prefill.

Publication and execution must not race. When a request completes with an export pending, the scheduler keeps the source pages allocated; the worker holds copy buffers and pinned indices until it records completion, and the finish receipt through vLLM's KV-transfer handshake lets the scheduler recycle the pages. A preemption fence drains pending exports before another request can overwrite their source pages. These rules cover the window between the last prefill write and manifest publication, which is the only period in which a source is both invisible and mutable.

Publishing whole pages rather than per-token entries is a deliberate constraint. It makes a source self-describing: a return can check the extent, layout, and digest in one step and can rely on the content being immutable for the life of the generation. It also makes the source cheap to address, because the manifest refers to ranges rather than individual tokens. The cost is granularity: a source is either present with its full extent or replaced by a shorter one (Section~\ref{sec:admission}). Section~\ref{sec:design-alternatives} discusses why we prefer this trade to incremental sources.

\subsection{Restoring only the missing suffix}
\label{sec:restore}

On a return, the device cache may already hold part of the history, because other calls or APC may have filled it. Let $n$ be the source extent in tokens, $h$ the APC prefix match, and $b$ the page size. The connector restores the suffix of length $\max(0,n-h)$: if $h<n$, the worker copies whole pages $h/b$ through $n/b-1$ into scheduler-assigned slots, and the engine computes any partial page and the appended tokens. A full device hit issues no restore, so retention never adds transfer work to a return that would have hit.

The two restore paths differ in what they overlap. Whole-range loading waits for the transfer before the full graph executes; it moves one contiguous range and keeps the execution graph intact. The layerwise variant overlaps copies with compute in a piecewise graph and can hide latency behind layer execution, at the cost of more scheduling boundaries. Both fill scheduler-assigned pages and use the existing device attention kernels, so a restore never changes the computation itself. Section~\ref{sec:eval-transport} shows that the choice matters: at the same capacities, a per-layer path completes three 32K restores per order while a pinned-chunk path completes 42, and only the latter turns retention into timely workflows when the engine is busy.

Lookup validates the digest and the source extent, and the worker checks source identity and pool layout before writing. Distinct destination slots prevent aliasing, and complete coverage keeps attention from reading stale data. If a source fails validation, the return falls back to prefill rather than restoring a partial or mismatched history.

\subsection{Reclaiming a generation by ownership}
\label{sec:retire}

A trusted owner sends an end event when it stops issuing calls for a generation. The private connector drains copies, removes the source and its manifest at the driver's serialized boundary, and returns the arena space. For content-addressed chunks, the end event makes the ended workflow's chunks candidates for reclamation. Let $\mathcal{O}(o)$ be the observed live owners of object $o$ and $\mathcal{R}(o)$ its active transfer references. Retirement requires
\begin{equation}
\label{eq:reclaim}
\mathcal{O}(o)=\varnothing \quad\land\quad \mathcal{R}(o)=\varnothing.
\end{equation}
Consider two workflows that share a system prefix and append different tool reports. When one ends, the other's keys protect the shared prefix, while the ended workflow's private suffix becomes eligible. A copy that is still reading a private chunk keeps that chunk valid until the reader releases it, and backend pin and reference-count checks apply as well. The condition is necessary in both directions: reclamation without it could free state that another live call can still read, and a rule that required more would leave private storage charged after every owner has gone.

\begin{algorithm}[t]
\caption{Retirement in the LMCache backend.}
\label{alg:retire}
\KwIn{ended workflow $w$ and the live prompts $\mathcal{L}$ observed at a serialized boundary}
\KwOut{private objects of $w$ with no remaining owner or copy}
$K\gets\textsc{Keys}(w)\setminus\bigcup_{\ell\in\mathcal{L}}\textsc{Keys}(\ell)$\;
\textbf{acquire} backend lock\;
\ForEach{$k\in K$}{
  $o\gets\textsc{Lookup}(k)$\;
  \If{$o$ is present, evictable, and has only the cache reference}{
    \textsc{RemoveWithoutForce}$(k)$\;
    \textsc{ForgetPolicyEntry}$(k)$\;
  }
}
\textbf{release} backend lock\;
\end{algorithm}

Algorithm~\ref{alg:retire} realizes Equation~\eqref{eq:reclaim} on LMCache's token-to-key map. The driver supplies the prompts and tokens it has already observed for the ended and still-live workflows, including earlier turns. Using the backend's own mapping makes shared chunks agree at exactly the boundaries that lookup uses. Under the backend lock, the port checks the current object's references and removes it without forcing deletion, so the check and the removal are atomic with respect to eviction. Other backends implement the same owner and reference guards; the rule is a contract over objects, not an LMCache-specific detail.

Retirement is not the same as eviction. A cache may still evict an idle live chunk under capacity pressure, in which case the next use of that chunk prefills. What the end event adds is a reason to reclaim private state that a capacity policy cannot see: after the end, the state has no owner, and no future use can be predicted from the request path. A general retention policy can still keep the object if it expects cross-workflow reuse, which is why the guards are stated as ownership conditions rather than as an immediate delete.

\subsection{Safety and progress}
\label{sec:reclaim-progress}

\para{Safety.} Restore checks the ready manifest and makes device writes visible before attention. Export holds source pages until acknowledgement. The LMCache port checks co-owners and readers at retirement. A trusted owner that closes a generation early can fall back to prefill on a later call, and a return that cannot validate a source falls back the same way. These checks make every reclamation decision reversible from the cache's point of view: the worst case is a prefill, never a read of state that another live call still owns.

\para{Progress.} A delivered end event and finishing copies let the private connector return space to its arena. For content-addressed caches, ordinary eviction can recover chunks that retirement skipped once references drain, and a retry on final reference release could recover them at once. A lost end event leaves private storage charged to its bounded arena, which bounds the damage; a caller lease could recover abandoned ownership after a crash. In the serialized C550 test, four workflows make twelve calls per order with matching outputs, and the port preserves eight shared keys per order after a co-owner finishes (Appendix~\ref{sec:app-attribution}).

\subsection{Admission into a bounded arena}
\label{sec:admission}

An export pays off only if a later return misses on device and avoids enough prefill to cover the copy. Our main policy backs up every eligible initial history. A selective variant backs up only when $D+q\geq(1-\alpha) C_d^{\mathrm{tok}}$, where $D$ sums the latest observed lengths of active workflows, $q$ is the incoming prompt length, and $C_d^{\mathrm{tok}}$ is the device pool in tokens; $\alpha$ sets the fractional headroom in the trigger. The estimate uses observed histories at the decision, so the trigger adapts to the load the engine has actually seen.

When the bounded arena cannot store a complete source, the default connector declines the copy and uses native execution on return. \textsc{Interlace-P}, the partial-source variant, retries with shorter page-aligned extents and publishes the successful extent with its own digest. It trades prefill avoided per history for coverage of more workflows, and Section~\ref{sec:eval-regime} measures that trade. Allocation failure before a copy and transfer failure after submission have different ownership consequences: shortening applies to the former, while the latter propagates as a failed operation and leaves the previous source intact.

\subsection{Alternatives}
\label{sec:design-alternatives}

A timer or a stall predictor answers \emph{when} to evict, but neither identifies \emph{who owns} the history. A timer can expire a live workflow's source during a long tool call, and a stall predictor is a prediction rather than an event; both fail at exactly the moment the interface is meant to help. Releasing at the last observed call fails too, because a workflow can return to a different engine or resume after a retry. The completion event avoids all three failure modes at the cost of one trusted caller signal (Section~\ref{sec:reclaim-progress}).

The alternative to immutable whole pages is an incremental source that appends each new page after a call. Incremental sources could extend coverage to growing histories, but they change the safety argument: a manifest would no longer describe a fixed extent, and a return would need to reason about which pages belong to the same generation. They also complicate charging: every appended page must be tracked, copied, and kept resident, and the cache would need to identify page ownership across generations. We keep whole sources for the primary design and revisit incremental coverage as future work in Section~\ref{sec:discussion}.

%% file: sections/implementation.tex
\section{Implementation}
\label{sec:impl}

\para{Connector.} Our single-rank connector extends vLLM~0.27's V1 KV-transfer API. Scheduler-side lookup and page binding pass metadata to the worker's load and save hooks; on C550, the binding maps page strides for fused K/V slots. LMCache's paged-transfer kernel copies between registered device tensors and a bounded pinned arena. The scheduler consumes a completion receipt from the worker before it returns a retained vLLM page to the free list. A run-scoped generation and a client-supplied workflow key bind each manifest to its worker. Every experiment uses unique workflow keys, and reusing a key for a new history requires a new generation. The engine keeps its existing attention kernels, prefill scheduler, and execution graphs, so a restored page is indistinguishable from a prefilled one.

\para{Ports into LMCache.} We implement the same retirement interface in two LMCache backends. The local CPU backend uses the locked operation in Algorithm~\ref{alg:retire}; C550, ROCm, and H20 use this path with their respective copy backends, and the H20 comparison uses the same LMCache V3 connector and Torch copy for both policies. On Ascend, the worker derives the protected keys and issues non-forced deletion through LMCache's multiprocessing service, leaving the installed model and transport in place. The port uses each backend's existing allocation and page movement. Layout checks cover Llama-2-7B MHA and Qwen3-8B GQA, including ROCm gfx1201.

\para{Fast restore on C550.} The default compatibility path gathers slots on the host and submits one copy per layer, repeating the gather and submission at every layer. The pinned-chunk path instead transfers a contiguous chunk spanning all layers in one nonblocking host-to-device copy, pinning the chunk when needed, and gathers and scatters on the device with the same slot map. The pinned path moves the per-layer gather off the host and batches the transfer across layers; both paths use the same host objects and save path, and Section~\ref{sec:eval-transport} crosses each with both retirement policies.

\para{Workload driver.} The driver waits for real tool jobs in persistent CPU-only workers and supplies their outputs to the next call. In the primary service a tool job leases one physical core, and an eight-core floor keeps the engine runnable while tool work is active; the engine's affinity is restored as leases return. The driver records request readiness, publications, tool boundaries, and end-event completion, so host reclamation is charged to the workflow that invokes it. This accounting is what lets Section~\ref{sec:eval-port} attribute the service change to the rule rather than to the driver.

%% file: sections/evaluation.tex
\section{Evaluation}
\label{sec:eval}

We test whether completion changes the service tail, whether the gain comes from the rule itself, whether retention is sufficient without fast restoration, and where host retention pays across platforms and competing designs.

\subsection{Protocol and Comparators}
\label{sec:eval-setup}

\para{Platform and workload.} The primary service runs BF16 Qwen3-8B on one 64\,GB C550 with 32 NUMA-local Xeon cores, vLLM~0.27, FlashAttention, full graphs, and 4,096-token chunked prefill. The narrow pool has 91,616 device KV slots (12.58\,GiB) and 16\,GiB of host KV. An open-loop source offers one workflow every 4\,s for 48 offers, alternating 1K and 32K private histories. Each initial call generates one token; each return generates 8 or 64 tokens, with EOS ignored. Two rounds of four or eight CPU regression modules produce reports that enter later prompts together with the model's text.

\para{Objective.} The deferred profile absorbs tool waits into a 30\,s arrival-to-completion budget. Tools take about 9\,s, leaving about 21\,s for three calls and queueing. Each call must publish first text within 10\,s of readiness, leave at most 1\,s between text publications or from the last text to call completion, and respond within 30\,s. At 18.94\,GiB of device KV, APC serves all 48 workflows on time at the offered rate, which establishes feasibility with effective reuse. Joint attainment requires 46 of 48 or more in each order, counting failures, rejections, and late offers. The interactive profile tightens the call bounds to 2\,s, 0.5\,s, and 15\,s with the same workflow deadline.

\para{Systems and protocol.} \sys{} is the private connector with full sources, \textsc{Interlace-P} admits partial sources, and LMCache+lifetime adds the completion rule to stock LMCache V3; we call this same-path transplant the \emph{port}. The released baselines are vLLM APC, vLLM CPU offload, and stock LMCache; the device lease and host idle timer are controls that use the same device pool and host budget as the other methods. Every pair runs on the same node with verified slots, identical offers, and reversed system order, and the weaker order bounds each claim, so a result is never a property of run order. Each system's selected setting is frozen before the reported paired runs. Bound sweeps re-score recorded timestamps rather than re-running, holding execution fixed across thresholds. Appendix~\ref{sec:app-workload} gives the calibration, the fourteen fully matched calibration pairs, and the memory measures; Appendix~\ref{sec:app-service} gives the extended per-order results.

\subsection{End-to-End Service and Streaming}
\label{sec:eval-e2e}

\begin{figure*}[t]\centering
\includegraphics[width=\textwidth]{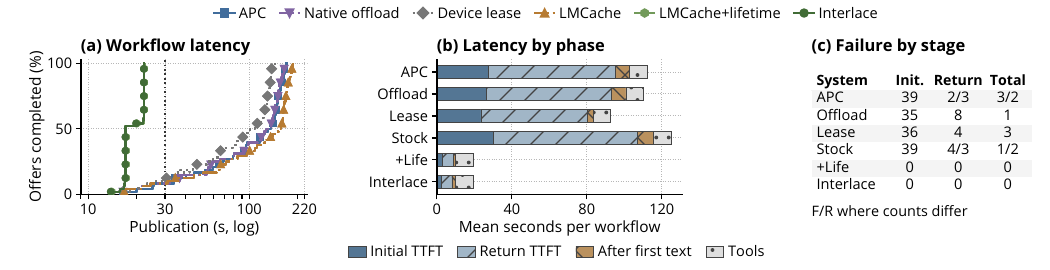}
\caption{Interlace meets the objective in both orders while the released baselines fail at the first return. Selected C550 replay with 12.58\,GiB device and 16\,GiB host KV. (a) Publication latency for 48 offers per order. (b) Mean latency by call and tool phase. (c) First failed call stage or workflow deadline after all calls pass. Marker fill identifies the order. Stock and +Life are the two LMCache policies.}
\label{fig:headline}
\end{figure*}

Completion pays through the shared engine, and the gain appears in the workflow tail. \sys{} serves 48/48 workflows on time in each order at a mean of 19.3\,s and a P95 of 22.1\,s (Figure~\ref{fig:headline}). The released baselines make 4/48 at 110-125\,s, and the strongest control, a device lease, reaches 5/48 at 92.7\,s. The saving sits where prefill is paid: the two return TTFTs sum to 5.4\,s instead of 67.5\,s, and short workflows that share the engine with long returns finish in 16.9\,s instead of 101.2\,s. A hit-rate view would report the same retained bytes for several policies; the service view separates them by an order of magnitude.

\begin{table}[t]\centering
\caption{The 48-versus-4 gap survives every single-bound change. Timely out of 48 offers (F/R). Each column changes one bound: first text to 5\,s, publication gaps to 50\,ms, the total workflow deadline to 180\,s, or scoring final publication alone at 180\,s.}
\label{tab:timing-sensitivity}
\setlength{\tabcolsep}{3pt}
\input{tables/timing-sensitivity-main.tex}
\end{table}

The gap holds under every single-bound change. With only the first-text bound tightened to 5\,s, both lifetime implementations still make 48/48 timely per order while every other system makes at most 3/48. Extending only the workflow deadline to 180\,s leaves APC at 7/48 and 6/48, and scoring final publication alone gives 48/48 (Table~\ref{tab:timing-sensitivity}). At 30\,s, the 48-versus-4 gap holds for both the publication and retirement clocks. The gain therefore comes from removing work, not from moving work past one particular bound.

\para{Streaming tradeoff.} A tight gap bound exposes an execution tradeoff rather than a correctness gap. Both implementations meet the 1\,s bound and the joint objective; at 50\,ms, LMCache+lifetime keeps 48/48 timely while the private connector falls to 1/48 per order (Table~\ref{tab:timing-sensitivity}). The private path publishes at full-graph step boundaries, and the port streams per layer, so a shared engine step can delay several streams: each private replay has 136 over-limit gaps across 46 steps, affecting up to three streams per step, with maximum gaps of 246 and 49.6\,ms. The private path still publishes first text sooner on average (summed TTFT of 8.05 versus 8.69\,s over three calls, Appendix~\ref{sec:app-bounds}). A service that bounds streaming gaps below 100\,ms should deploy the port; a first-text-dominated service can use the private connector.

\subsection{Causal Isolation on the Same Cache Path}
\label{sec:eval-port}

\begin{figure*}[t]\centering
\includegraphics[width=\textwidth]{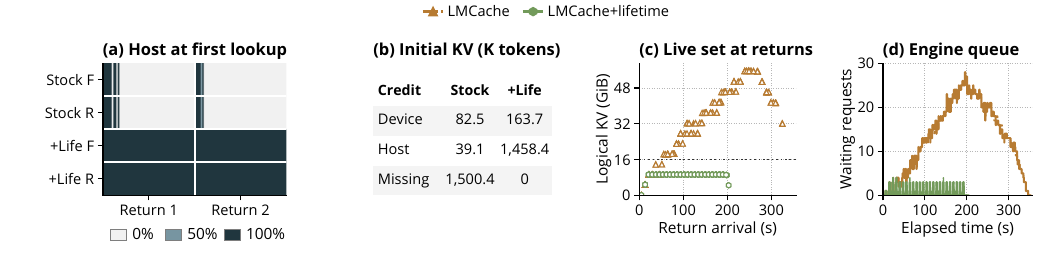}
\caption{Retirement turns incomplete host lookups into complete restores and shrinks the live set. Same-path LMCache pair with 24 tool leases. (a) First host lookup. (b) Initial-token coverage from maximum logged device credit and completed host loads over 96 returns per order. Missing means neither credit. (c) Logical live, prefilled initial histories at returns. (d) Engine waiting queue. Token counts agree across orders.}
\label{fig:attribution}
\end{figure*}

\begin{table*}[t]\centering
\caption{One changed rule turns 4/48 into 48/48 on the same LMCache path. Primary C550 LMCache, 48 offers per order. Leases are stock/port and results are forward/reverse. The query-off control disables stock's allocator query. Retirement still records allocator state.}
\label{tab:lifetime-replication}
\input{tables/lifetime-replication-main.tex}
\end{table*}

The causal test holds the cache fixed and changes one rule. On the same LMCache allocation, lookup, transfer, and capacity eviction path, adding completion raises attainment from 4/48 to 48/48 per order and lowers the mean from 125.0 to 19.5\,s (Table~\ref{tab:lifetime-replication}); a separately tuned pair reproduces the gain with a different tool limit. The result is not the allocator query: switching the stock cache's occupancy query off leaves its mean near 125\,s and its count at four, with means of 124.88/125.01\,s and 125.22/125.15\,s across the two orders. What changes the outcome is the information at completion, not the bookkeeping that records it. With retirement bookkeeping, the port runs at 19.49/19.48\,s.

Two implementations show that the gain comes from the contract rather than from a particular cache. \sys{} is the contract's reference implementation on vLLM's KV-transfer API: it manages workflow-owned sources in a bounded arena, restores whole ranges for full-graph execution, and shortens a source when the full history will not fit (Section~\ref{sec:eval-regime}). The port instead acts on the cache's existing objects, data path, and eviction policy. The two differ by at most 0.17\,s.

\para{What a return finds.} The difference is concrete: a return either finds its history or starts over. At workflow 4's second return, with three workflows finished and 9.28\,GiB of live prefilled histories in both systems, the call has zero device credit. The stock cache supplies 15,104 of its 32,768 initial tokens and responds in 12.40\,s, while retirement preserves the complete history and responds in 3.63\,s. The shift repeats across the cohort: full initial-history availability at the first host lookup rises from 11 to 96 returns per order (Figure~\ref{fig:attribution}a), recorded restores rise from 8 to 91, and the remaining five returns hit device-resident history.

The missing coverage is missing data movement, not a measurement artifact (Figure~\ref{fig:attribution}b). Returns request 1.622 million initial tokens per order; at least 1.500 million of them under stock lack a recorded device credit or completed host load, while the port's records credit the whole initial range. We charge each return separately, since the same lost history can generate work twice, and stop counting at the initial-prefix boundary; suffixes built from model outputs and tool reports are excluded from both tallies. The consequence is a larger live set: as delayed workflows accumulate, logical live initial histories at returns reach 55.69\,GiB under stock and 9.28\,GiB under retirement, while the private connector's measured peak live payload is 13.91\,GiB, close to the 13.92\,GiB resident reference.

\begin{figure*}[t]\centering
\includegraphics[width=\textwidth]{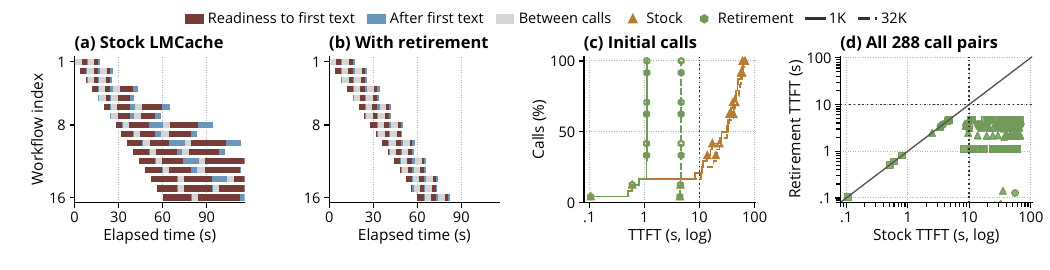}
\caption{The gain reaches calls that never had a history of their own. Same-path LMCache delays. (a,b) First 16 offers, forward order. (c) Initial TTFT for 24 calls per length, system, and order. (d) All 288 pairs. Squares, circles, and triangles denote initial calls, first returns, and second returns. Open marks show reverse order.}
\label{fig:matched-calls}
\end{figure*}

\para{Who benefits.} The gain reaches calls that never had a history of their own. The peak waiting queue falls from 28 to 4, and readiness-to-first-text for 1K \emph{initial} calls drops from a median of 28.4/28.6\,s to 1.10\,s in both orders (Figure~\ref{fig:matched-calls}). Each stock order has 123 calls over 10\,s to first text, 39 of them initial calls, and every matched call with retirement stays within 10\,s. The median readiness-to-dispatch interval moves only from about 0.2 to 0.4\,s, so the improvement lies after the driver submits the call: a cold request with the same prompt and no host history of its own benefits because the engine replays less prefill for other workflows' returns.

The effect compounds as the cohort ages (Table~\ref{tab:feedback-wave}). After the first 16 offers, stock records zero host restores for the remaining 64 returns per order, and its median short-call TTFT rises from about 4.5 to 50\,s even though those calls have the same 1K length throughout. The port keeps restoring histories, with median short-call TTFT near one second for the whole cohort. The saving also shows up as less shared-engine work: at common 24-lease settings in the query-control block, sampled stock consumes 6.77\,s of summed engine-step wall time per workflow against 3.09\,s for retirement, more than the 4\,s offer interval, and the separately selected configuration cuts drain from 352.4 to 204.6\,s and host CPU work from 1,160 to 907 core-seconds.

\para{Cost.} The rule is cheap at the moment it acts. In the fixed pair, the port's per-order P95 from final publication to the barrier is about 24\,ms, including the driver's retirement work and the port's key derivation, deletion, and accounting, and that interval stays on the workflow clock. The shorter drain then reduces the process DRAM integral from 7,072/7,251 to 4,146/4,199\,GiB-s in the fixed orders. The allocator keeps its configured reservation, so the integral reflects process memory during the run, including tool workers and pools; the physical high-water mark and the resident reference answer the separate question of how much initial-history payload must fit at once.

\subsection{Retention and Restoration Speed}
\label{sec:eval-transport}

\begin{table}[t]\centering
\caption{Retention alone leaves the score at 4/48; only fast restores with retirement reach 48/48. Second C550 with 12.58\,GiB device and 16\,GiB host KV. Cells give mean publication latency and timely counts out of 48 in each order. Section~\ref{sec:impl} defines the two H2D paths.}
\label{tab:main-factorial}
\setlength{\tabcolsep}{4pt}
\input{tables/transport-factorial-main.tex}
\end{table}

Retention is necessary but not sufficient: history must also arrive in time. The second C550 crosses the completion rule with the two restore paths at the same KV capacities (Table~\ref{tab:main-factorial}), and a separate comparison holds the completion rule fixed. The per-layer path completes only three 32K restores per order, at a median of 2.14\,s, while pinned chunks complete 42 at 0.23\,s. Successful or partial retrievals rise from 12 to 91 per order and allocator no-space warnings disappear, because slow restores keep histories live across more arrivals and feed the demand feedback of Section~\ref{sec:bg-thrash}. A prepared page-restore probe confirms that transfer dominates the cost: device copy takes 99.5\% or more of the profiled time at 35.2\,GB/s (Appendix~\ref{sec:app-restore}).

The factorial makes the requirement explicit. Stock restores 39,168 tokens per order on either path; LMCache+lifetime on the per-layer path recovers 141,824 and 173,824; all three serve 4/48 timely, as does native CPU offload. Only the completion rule with pinned chunks restores 1,460,736 tokens per order and serves 48/48. Keeping useful history and restoring it quickly are jointly required, and neither half moves the score alone. This is the second design lesson: an ownership signal without a fast path changes which histories are resident but not when they arrive.

\subsection{The Region Where Host Retention Pays}
\label{sec:eval-regime}

\begin{table*}[t]\centering
\caption{The rule pays only where the device misses, the host holds the live set, and cold calls leave engine time. C550 timely counts out of 48 and mean publication (s). Both orders give the same counts. At 0.25/s, device sweeps hold host KV at 16\,GiB and host sweeps hold device KV at 12.58\,GiB. Rate sweeps use 12.58/12\,GiB. Bold meets the joint objective. A hyphen marks unavailable or unmatched work.}
\label{tab:regime}
\input{tables/body-regime.tex}
\end{table*}

\begin{figure}[t]\centering
\includegraphics[width=\columnwidth]{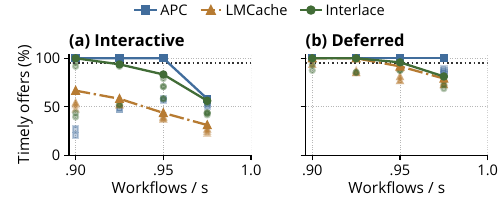}
\caption{Selective backup tracks APC where the device already covers history. Wide-device 1K/16K C550 service. Light marks show all configurations. Heavy marks show the best weaker-order count per family and rate (48 offers per order). The line marks 95\%.}
\label{fig:load}
\end{figure}

The capacity and load interventions expose three conditions under which the rule pays: the device must miss on returns, the host must hold the live set, and cold calls must leave engine time for restores.

\para{Device coverage.} When the device pool covers the working set, the rule has nothing to reclaim: at 18.94 and 28.48\,GiB device KV, APC serves all 48 on time, and unused host copies add about 1.1\% to completion latency. The same boundary appears with load: reducing arrivals to 0.1875 or 0.125 workflows/s at 12.58\,GiB restores device reuse (Table~\ref{tab:regime}). In the wider-pool 1K/16K series, APC meets the objective up to 0.950 and 0.975 workflows/s under the two profiles while unconditional backup reaches 0.900 and 0.950, and selective backup recovers APC behavior by not spending copies where the device already covers the history (Figure~\ref{fig:load}). Device coverage is cheap to measure from counterfactual device-only hits, and it tells a deployment whether host retention has anything to add.

\para{Host capacity.} The host tier pays only when it is sized to the resident set. At 12.58\,GiB device KV and 0.25 workflows/s, 16\,GiB holds the 13.92\,GiB reference set, and both implementations then make all 48 workflows timely. The wide-host experiment of Section~\ref{sec:bg-host} shows the alternative: stock LMCache reaches the same attainment when provisioned to keep almost the entire cohort's copies. Workload turnover, not capacity alone, separates the two host budgets. Below the resident set, admission decides who gets the remaining space.

\begin{figure*}[t]\centering
\includegraphics[width=\textwidth]{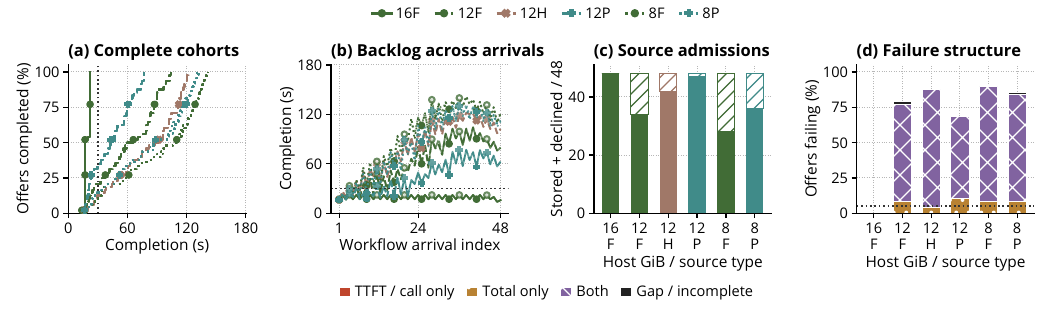}
\caption{Below the resident set, partial admission retains more histories than full or half sources. C550 host pressure at 12.58\,GiB device KV and 0.25 workflows/s. F, H, and P denote full, fixed-half, and partial sources. (a,b) Latency distribution and arrival position in both orders. (c) Forward stores, with declines hatched. (d) Failure causes averaged across orders. Each order has 48 offers.}
\label{fig:host-pressure}
\end{figure*}

At 12\,GiB, full sources fit for 34 of 48 forward offers and 10/48 are timely per order (Figure~\ref{fig:host-pressure}); fixed-half sources admit 42 histories but raise mean publication from 62.0 to 79.7\,s with only 6/48 timely, and partial sources retain 47 histories, shortening 19, for a mean of 44.1\,s and 15/48 timely. The configurations separate how many histories are admitted from how much repeated prefill they avoid, and even partial admission deteriorates over arrival position: the first, middle, and last thirds of the forward cohort deliver 12, 3, and 0 timely workflows (Figure~\ref{fig:host-pressure}b). Early misses raise the cost for later arrivals. At 8\,GiB the budget cannot cover the sources: full and partial sources make 5 and 7 timely and reach allocator peaks of 5.88 and 8.00\,GiB, because whole-source allocation can fail while capacity remains and the host tier duplicates histories that stay on the device.

\para{Cold-call headroom.} When cold calls consume the budget, reclamation cannot rescue the service: at 0.5 workflows/s with long histories, restoration lowers the best observed mean from 154.7 to 54.7\,s while every method makes at most 6/48 timely, and 22-29 workflows first violate a bound on the initial call. Reducing prefill on returns helps after a device miss, but the engine still owes every cold first call.

\subsection{Across Platforms and Competing Designs}
\label{sec:eval-platforms}

\begin{figure*}[t]\centering
\includegraphics[width=\textwidth]{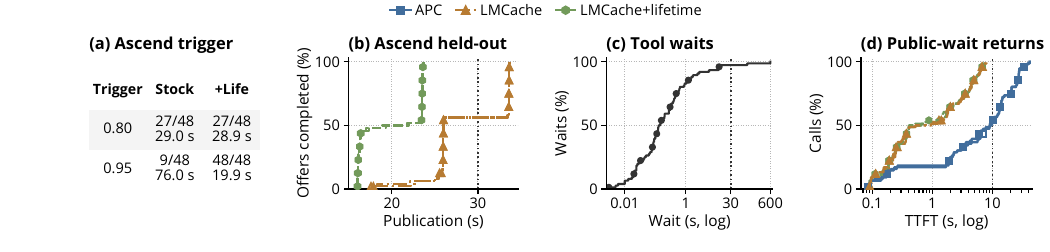}
\caption{Ascend and public waits reproduce both the gain and its ceiling. Ascend service and the public-wait workload. (a) Trigger calibration on Qwen3-14B at 11\,GiB host KV: per-order attainment and paired mean latency. (b) Held-out offers at each policy's selected trigger. (c) The 76 prescribed tool waits across 38 workflows. (d) Returning-call TTFT at 40\,GiB host KV under the same waits. Panels (a,b) and (c,d) are the blocks of Section~\ref{sec:eval-platforms}. Open marks are the reverse order.}
\label{fig:external}
\end{figure*}

A platform with a slower host backend changes the shape of the delay rather than only its size. On Ascend with Qwen3-14B, 9.22\,GiB device KV, and 11\,GiB host KV, stock and retirement both make 27/48 timely at a trigger of 0.80, while at 0.95 they make 9/48 and 48/48 (Figure~\ref{fig:external}a); the selected triggers are 0.80 and 0.95. On held-out offers the port averages 19.90\,s with 48/48 timely against 28.91\,s and 27/48 for stock, and performs 69 host retrievals per order versus 24. With waiting depth zero, the gain is intra-workflow: stock meets the per-call bounds, but delays accumulate across turns and push 21 short workflows past the total deadline, whereas on C550 the same work also delays other workflows through the queue. The boundary mirrors C550: with a 15\,GiB host block both policies make every workflow timely at about 19.3\,s, whereas APC at the matched pool takes 54.88\,s and reaches 19.09\,s only with a 27.29\,GiB device pool. On a 910C node at the same trigger, publication improves by 3.85\% and 6.62\% across orders, yet both methods serve 0/48: a slower runtime can exhaust a budget that the rule cannot recover.

\para{Public waits.} A second workload separates time away from the engine from work at the engine. We transfer 76 waits from 38 TraceLab sessions into a factual tool service with frozen CI tasks and natural EOS; each workflow runs two real CPU tools and receives two prescribed waits before its dependent calls. The waits span 3\,ms to 602\,s and sum to 775.8\,s across the 76 events (Figure~\ref{fig:external}c), with Poisson arrivals at 0.0625 workflows/s, so generated work is matched while the time away varies. With enough host capacity, capacity dominates the rule: at 40\,GiB the port and stock both average 44.3\,s against 70.5\,s for matched APC (Table~\ref{tab:publicwait-main}), and both make 29/38 timely. With a tight pool, the rule's information matters: in the 16\,GiB block the timer retrieves 38/41 spans, the no-expiry control 39/39, and the port 54/53, which lowers mean latency by 9.1-14.1\% against the timer and by 11.7-15.8\% against stock. The prescribed waits cap what any system can attain: two workflows exceed 30\,s from their waits alone, so 36/38 is an upper bound even for instantaneous execution, and we score raw counts against it. A prespecified 40\,GiB diagnostic subtracts the waits and keeps the call bounds; the host methods then serve 35/38 timely against 12/38 and 11/38 with APC.

\begin{table*}[t]\centering
\caption{Capacity dominates at 40\,GiB; information matters at 16\,GiB. Two Ascend blocks with 38 public wait pairs and real tools and model calls. F/R are the orders. Mean and P95 include waits, which cap timely workflows at 36 of 38. Retrieves count completed host loads and are measured across methods at 16\,GiB.}
\label{tab:publicwait-main}
\input{tables/publicwait-main.tex}
\end{table*}

\para{GPU platforms.} A wide device pool leaves little room for host retention. On an H20 GPU at 18.90\,GiB, APC and CPU offload both attain 48/48 at about 20.3\,s (Table~\ref{tab:h20-main}), yet retirement still improves both orders on LMCache's same Torch copy path, to 48/48 at 21.19\,s and 28/48 at 59.26\,s with P95s of 23.90 and 156.00\,s. The slower order shows why: a 32K return overlaps a cold prefill and restores only 13,056 tokens from host, so its TTFT moves from 0.11 to 12.73\,s while the peak queue grows from 4 to 13. Under the tighter 12.58\,GiB pool native offload remains faster and every system serves at most 3/48. On AMD, cold calls dominate: 44 or 45 first calls per run exceed the first-text bound before any history exists, and every configuration serves 1/48, so the device pool rather than the host policy sets the outcome. The cross-platform result is consistent with the C550 regime: completion changes service where device coverage fails, host capacity fits the live set, and cold calls leave time for restores.

\begin{table*}[t]\centering
\caption{A wide device pool bounds where host retention can help. Matched-device H20 means and timely counts by order or Poisson cohort ($n=200$). Host methods use 16\,GiB. The omitted 200-offer APC comparison has an external CPU metering anomaly in one cohort (Appendix~\ref{sec:app-h20}).}
\label{tab:h20-main}
\input{tables/h20-main.tex}
\end{table*}

\para{Competing designs.} Two released workflow-aware caches show what the signal buys relative to designs that already act on workflow structure. TokenCake's public vLLM-0.22 migration, run with the released predictor, scheduler, manager, and device kernels~\cite{tokencakecode}, serves 1/16 per order at 8\,GiB of host KV, and at 6\,GiB its default serves 3/16 and 1/16 while its six-second estimate serves 1/16 in both orders. Both LMCache policies recover 189,136 host tokens per order at that budget, against 35,408 and 24,528 for the published predictor (Table~\ref{tab:closest-main}). The difference is what the two signals protect, not how well each is scheduled: a stall predictor estimates when a tool ends, while completion observes that the workflow has ended.

The same-engine KVFlow comparison marks the benefit ceiling. The released KVFlow--ScaleSim engine with its retirement variant and with the LMCache port all cover the 96 returning initial histories per order; the two serve all 48 workflows at 19.84\,s, and the port releases the equivalent of 72,600 tokens per order without changing a single return hit. When a policy already recovers every return history, completion adds storage discipline but no new coverage, so the gain must come from elsewhere; the cross-engine block shows that elsewhere, where the released combined engine serves every workflow on time ahead of the LMCache port. The host idle timer completes the picture: a time-based policy cannot see which paused histories are live, so a 30\,s horizon that exceeds the longest observed 21.44\,s dispatch interval expires no chunks, while a shorter horizon removes live history. The comparison therefore isolates information from mechanism.

\begin{table*}[t]\centering
\caption{Released workflow-aware caches mark the coverage and ceiling of the completion signal. AMD released baselines. Cells give mean publication (s) and timely counts by order. TokenCake uses 16 offers per block and its documented estimate in the 6\,s row. KVFlow uses 9 billion host bytes across engines and 6 billion in the same-engine control, which retains the released cache policy.}
\label{tab:closest-main}
\input{tables/closest-main.tex}
\end{table*}

\subsection{What the Evaluation Establishes}
\label{sec:eval-takeaways}

Three findings organize the results. Completion is a causal service input: on an unchanged data path it turns 4/48 into 48/48, and the gain reaches calls that never had a history. Retention is only half of the requirement: the same rule leaves the score at 4/48 until restores are fast enough to arrive while the engine is busy. And the rule pays in a measurable regime: device coverage, host capacity relative to the resident set, and cold-call headroom determine whether completion changes service or only adds backup cost. The cross-platform and cross-design experiments reproduce both sides of this picture outside the primary node.

%% file: tables/timing-sensitivity-main.tex
\begin{tabular}{@{}lrrrr@{}}
\toprule
\textbf{System} & \textbf{\shortstack{TTFT\\5\,s}} & \textbf{\shortstack{Gap\\50\,ms}} & \textbf{\shortstack{Workflow\\180\,s}} & \textbf{\shortstack{Publication\\180\,s}} \\
\midrule
APC & 2/2 & 0/0 & 7/6 & \textbf{48/48} \\
Native offload & 3/3 & 0/0 & 5/5 & \textbf{48/48} \\
Device lease & 3/3 & 1/1 & 8/8 & \textbf{48/48} \\
LMCache & 3/3 & 3/3 & 5/6 & 43/43 \\
LMCache+lifetime & \textbf{48/48} & \textbf{48/48} & \textbf{48/48} & \textbf{48/48} \\
\textsc{Interlace} & \textbf{48/48} & 1/1 & \textbf{48/48} & \textbf{48/48} \\
\bottomrule
\end{tabular}

%% file: tables/lifetime-replication-main.tex
\begin{tabular*}{\textwidth}{@{\extracolsep{\fill}}lrrrrrr@{}}
\toprule
 & \multicolumn{3}{c}{Stock LMCache} & \multicolumn{3}{c}{LMCache with retirement} \\
\cmidrule(lr){2-4}\cmidrule(l){5-7}
\textbf{Setting (tool leases)} & \textbf{Mean (s)} & \textbf{Drain (s)} & \textbf{Timely} & \textbf{Mean (s)} & \textbf{Drain (s)} & \textbf{Timely} \\
\midrule
Fixed (24/24) & 125.04 / 124.93 & 352.2 / 352.6 & 4 / 4 & \textbf{19.48 / 19.48} & \textbf{204.5 / 204.5} & \textbf{48 / 48} \\
Selected (16/24) & 125.07 / 125.08 & 352.2 / 352.7 & 4 / 4 & 19.49 / 19.49 & 204.7 / 204.6 & \textbf{48 / 48} \\
Stock query off (24/24) & 125.22 / 125.15 & 352.5 / 352.3 & 4 / 4 & 19.49 / 19.48 & \textbf{204.5 / 204.4} & \textbf{48 / 48} \\
\bottomrule
\end{tabular*}

%% file: tables/transport-factorial-main.tex
\begin{tabular}{@{}lrr@{}}\toprule
\textbf{Restore path} & \textbf{Stock LMCache} & \textbf{With retirement} \\
\midrule
Per-layer H2D & 145.05\,s (4) & 136.53\,s (4) \\
Pinned chunk & 145.48\,s (4) & \textbf{20.39\,s (48)} \\
\bottomrule\end{tabular}

%% file: tables/body-regime.tex
\begin{tabular*}{\textwidth}{@{\extracolsep{\fill}}lrrrrrrr@{}}\toprule
 & \multicolumn{3}{c}{Device KV (GiB)} & \multicolumn{2}{c}{Host KV (GiB)} & \multicolumn{2}{c}{Arrival rate (/s)} \\
\cmidrule(lr){2-4}\cmidrule(lr){5-6}\cmidrule(l){7-8}
\textbf{System} & \textbf{12.58} & \textbf{18.94} & \textbf{28.48} & \textbf{8} & \textbf{12} & \textbf{.125} & \textbf{.1875} \\
\midrule
vLLM APC & 4 (112.2) & \textbf{48} (18.7) & \textbf{48} (18.7) & 4 (112.3) & 4 (112.3) & \textbf{48} (13.8) & \textbf{48} (12.8) \\
Stock LMCache & 4 (125.1) & \textbf{48} (19.3) & \textbf{48} (19.3) & 4 (129.5) & - & \textbf{48} (14.1) & \textbf{48} (13.1) \\
LMCache+lifetime & \textbf{48} (19.5) & \textbf{48} (19.0) & \textbf{48} (19.0) & 4 (129.8) & - & \textbf{48} (14.1) & \textbf{48} (13.0) \\
\textsc{Interlace} & \textbf{48} (19.3) & \textbf{48} (19.0) & \textbf{48} (19.0) & 5 (92.4) & 10 (62.0) & - & - \\
\textsc{\textsc{Interlace}-P} & - & - & - & 7 (82.6) & 15 (44.1) & \textbf{48} (13.9) & \textbf{48} (13.0) \\
\bottomrule
\end{tabular*}

%% file: tables/publicwait-main.tex
\begin{tabular}{@{}rlrrrr@{}}\toprule
\textbf{Host GiB} & \textbf{Method} & \textbf{Mean F/R (s)} & \textbf{P95 F/R (s)} & \textbf{Timely F/R} & \textbf{Retrieves F/R} \\
\midrule
40 & vLLM APC & 70.37 / 70.63 & 151.02 / 151.14 & 12 / 11 & - \\
 & Stock LMCache & \textbf{44.24 / 44.28} & 131.11 / 130.92 & \textbf{29 / 29} & - \\
 & LMCache+lifetime & 44.27 / 44.26 & \textbf{130.95 / 131.02} & \textbf{29 / 29} & - \\
\midrule
16 & vLLM APC & 70.74 / 71.25 & 151.10 / 148.41 & 12 / 10 & - \\
 & Stock LMCache & 58.35 / 57.94 & 148.51 / 148.40 & 13 / 13 & 40 / 42 \\
 & Host idle 30 s & 56.70 / 56.82 & 148.39 / 148.49 & 13 / 13 & 38 / 41 \\
 & No expiry & 57.51 / 57.53 & 148.32 / 148.44 & 13 / 14 & 39 / 39 \\
 & LMCache+lifetime & \textbf{51.54 / 48.79} & \textbf{146.26 / 146.56} & \textbf{17 / 21} & \textbf{54 / 53} \\
\bottomrule\end{tabular}

%% file: tables/h20-main.tex
\begin{tabular*}{\textwidth}{@{\extracolsep{\fill}}lrrrrrr@{}}\toprule
 & \multicolumn{2}{c}{12.58\,GiB device, $n=48$} & \multicolumn{2}{c}{18.90\,GiB device, $n=48$} & \multicolumn{2}{c}{12.58\,GiB device, $n=200$} \\
\cmidrule(lr){2-3}\cmidrule(lr){4-5}\cmidrule(l){6-7}
\textbf{System} & \textbf{Mean (s)} & \textbf{Timely} & \textbf{Mean (s)} & \textbf{Timely} & \textbf{Mean (s)} & \textbf{Timely} \\
\midrule
vLLM APC & 192.67 / 192.76 & 3 / 3 & \textbf{20.28 / 20.26} & \textbf{48 / 48} & - & - \\
Native CPU offload & \textbf{184.94 / 184.76} & 3 / 3 & 20.32 / 20.32 & \textbf{48 / 48} & \textbf{23.45 / 61.42} & \textbf{163 / 75} \\
Stock LMCache & 232.77 / 236.70 & 3 / 3 & 202.12 / 200.99 & 4 / 6 & 132.26 / 275.30 & 46 / 24 \\
LMCache+lifetime & 225.58 / 241.18 & 2 / 2 & 21.19 / 59.26 & 48 / 28 & 121.98 / 251.39 & 47 / 24 \\
\bottomrule
\end{tabular*}

%% file: tables/closest-main.tex
\begin{tabular*}{\textwidth}{@{\extracolsep{\fill}}lrr@{\hspace{12pt}}llr@{}}\toprule
\multicolumn{3}{@{}l}{TokenCake migration, 3\,GiB device} & \multicolumn{3}{l}{KVFlow + ScaleSim, 5\,GiB device} \\
\cmidrule(lr){1-3}\cmidrule(l){4-6}
\textbf{Method} & \textbf{8\,GiB host} & \textbf{6\,GiB host} & \textbf{Offers, scope} & \textbf{Method} & \textbf{Mean (timely)} \\
\midrule
TokenCake & 60.23 (1/1) & 57.75 (3/1) & 16, cross-engine & KVFlow + ScaleSim & 19.64 (16/16) \\
TokenCake, 6\,s & - & 60.21 (1/1) &  & LMCache+lifetime & 29.47 (3/6) \\
Stock LMCache & \textbf{22.25 (16/16)} & \textbf{22.24 (16/16)} & 48, same engine & KVFlow + ScaleSim & \textbf{19.84 (48/48)} \\
LMCache+lifetime & \textbf{22.25 (16/16)} & \textbf{22.24 (16/16)} &  & With retirement & \textbf{19.84 (48/48)} \\
\bottomrule
\end{tabular*}

%% file: sections/discussion.tex
\section{Discussion}
\label{sec:discussion}

\para{What completion changes.} Completion is an input to a caching policy, not a replacement for one. It changes service when three conditions hold: the device misses on returns, the host can hold the live set, and restoration leaves enough engine time for cold calls. Each condition is measurable before deployment. Device coverage bounds what host recovery can save: in the 32K run at 0.375 workflows/s, APC covers 99.84\% of returning tokens, and 111.27\,GiB of backup yields zero restores. The first missed bound locates where extra work helps: at 0.5 workflows/s most misses begin on cold calls; at 0.25 workflows/s with a narrow pool, reusing returns relieves cold-call delays; on Ascend, slow returns exhaust the workflow deadline with an empty queue. A deployment that measures these two quantities knows whether to retain, how much to retain, and whether restoration is the next bottleneck.

\para{Sizing the host tier.} Thrashing keeps work live longer and inflates its high-water mark, so the host tier should be sized from a low-load resident reference rather than from the bytes a busy run produces. Our 16\,GiB host pool leaves room above the 13.92\,GiB reference, and the same reference predicts the narrow device pool where APC covers returns. A deployment can measure its own reference from a short low-load run and size both pools from it. Deployments that retain growing suffixes, share prefixes, or stage concurrent copies must account for those bytes separately, because the reference covers initial histories.

\para{Lessons for cache interfaces.} Three properties made the signal transferable. It is already available, because the caller knows when it stops calling. It names the object, because the workflow key ties the event to exactly the private state that becomes idle. It composes, because the rule only gates deletion and leaves the cache's admission, eviction, and prefetch policies in charge of everything else. A timeout or an idle counter supplies only the first property and cannot separate a paused workflow from a finished one; a predictor adds a model of tool behavior without the ownership guarantee. Completion is the smallest signal that carries all three properties.

\para{Combining with existing policies.} The space released on completion depends on how much history is private. Device hits can also leave host access times stale, expiring copies during a live workflow. A cache can release private claims at completion and use recency or prefetch for the remaining objects. KVFlow's same-engine result marks the limit: when a policy already supplies every return history, completion adds storage discipline but no new coverage (Section~\ref{sec:eval-platforms}). Completion supplies the ownership input that a recency policy cannot observe; the cache's own policy then manages everything that remains. This separation is what lets the rule be ported to caches with different allocation, mapping, and transfer backends without changing their policies.

\para{Cost of the signal.} The rule adds no work to the model path: the end event arrives after the final response, and export runs after prefill. In the fixed pair, the port's P95 from final publication to the completion barrier is about 24\,ms, including key derivation, deletion, and accounting (Section~\ref{sec:eval-port}). The measured cost of retaining a history is the export copy; the measured cost of releasing it is one end event and a bounded scan over the ended workflow's keys.

\para{Assumptions and extensions.} The interface assumes a trusted completion signal and a serialized retirement boundary. Both hold in a serving driver that owns the request loop; an untrusted caller would need an admission-controlled endpoint, and a concurrent retirement would need a consistent owner view and a release path for outstanding references (Section~\ref{sec:reclaim-progress}). Growing histories are the main coverage gap: the evaluated connector saves an initial source whose prefix remains stable across tool calls, which covers 21\% of returning tokens in a public 27-call branching coding DAG (Appendix~\ref{sec:app-alternatives}). Incremental sources could extend coverage, but they would need to identify which new pages belong to the same generation and to charge their tracking, copy, and residency costs to the service. Longer services change the arrival mix, tool intervals, and the amount of history acquired between calls. The same three conditions predict whether the rule pays in those settings, because they describe the workload and the engine rather than this implementation.

%% file: sections/related.tex
\section{Related Work}
\label{sec:related}

\subsection{Application Lifetime Information}
Storage View associates private KV with sessions~\cite{storageview}, and FreeInference traces application end and mutation events~\cite{fromrequeststosessions}. KVTether uses mutation, fork, and termination events for admission and eviction~\cite{kvtether}; our rule keeps no per-state bookkeeping on the call path and acts on the observed completion together with the cache's own owner map. InferCept swaps or discards interrupted requests~\cite{infercept}. TokenCake uses stalls and estimated duration~\cite{tokencake}, and KVFlow and ScaleSim use the graph and invocation distance~\cite{kvflow,scalesim}; both predict when a workflow will next access its state, whereas completion observes that the workflow has stopped. Appendix~\ref{sec:app-amd} compares the release and reclamation rules of these systems. In our design, completion releases an ownership claim: a shared chunk can remain useful to other workflows, and a running copy can delay reuse even after every owner closes. Section~\ref{sec:eval-port} measures how enforcing that boundary changes both returns and unrelated cold calls.

\subsection{Reuse and Shared Execution}
Parrot exposes dependencies across calls~\cite{parrot}, PagedAttention and RadixAttention match device prefixes~\cite{vllm,sglang}, and CachedAttention, Pensieve, LMCache, and Mooncake retain KV across requests or tiers~\cite{cachedattention,pensieve,lmcache,mooncake}. Agent scheduling and timed retention use workload recurrence~\cite{kvcachewild,continuum,mori}, and working-set analysis relates demand to admission~\cite{workingset,thrashing}. These mechanisms decide what to keep from access patterns, sizes, or predicted reuse; none of them observes workflow completion as an ownership event. Completion complements them by releasing private history and reducing the repeated prefill that reaches the scheduler, and it can be added to their retention policies without replacing them.

\subsection{Serving and Prefill Scheduling}
Chunked prefill and disaggregation change how prefill competes with decode~\cite{sarathi,distserve}, and admission control and scheduling determine which requests wait. Host retention changes the amount of prefill that arrives at the scheduler at all, so its benefit appears as a reduction in queueing rather than as a change in scheduling policy. Our evaluation holds the scheduler and engine fixed and varies only the reclamation information, which is what makes the service effect attributable to completion.

Prior systems infer future reuse either from past access, through recency, frequency, or invocation distance, or from application structure such as stalls and dependency graphs. Completion adds a third kind of input: an observed ownership boundary that no access-based policy can infer, because a paused workflow and a finished one look identical to the cache. The boundary is per object and per workflow, so it composes with any of those policies; our experiments isolate its effect by holding the rest of the cache, the engine, and the scheduler fixed.

%% file: sections/conclusion.tex
\section{Conclusion}
\label{sec:conclusion}

In this paper, we studied host KV retention for tool-calling agent workflows. We characterized the feedback loop through which a missed return delays unrelated calls, defined workflow completion as an ownership event for host KV, and showed that reclamation guarded by observed owners and outstanding copies lets a host cache return a private history when its workflow stops calling. \sys{} turns the event into a small lifetime interface and carries it into a vLLM connector and two LMCache backends; a second C550 isolates fast restoration as an independent requirement. Across a C550 service, the same-path LMCache transplant turns 4/48 into 48/48 timely workflows and lowers the mean from 125.0 to 19.5\,s, and the interface transfers to an Ascend NPU, an H20 GPU, and an AMD GPU, where device coverage, host capacity, and cold-call headroom determine the gain. Incremental sources and completion events that cross engines are natural extensions left as future work.

%% file: sections/appendix.tex
\section{Workload and Measurement Methodology}
\label{sec:app-workload}

\subsection{Trace and calibration}
\label{sec:app-trace}

Table~\ref{tab:trace-distribution} summarizes the TraceLab cohort used to derive the workload shape; we retain the 605 records without tool durations in call and session counts. With a 40,960-token input-plus-output limit, 10.68\% of calls fit individually and 2.60\% belong to sessions in which every call fits.

\begin{table*}[t]\centering
\caption{TraceLab token counts, calls per session, and tool wall time. Tool-wall quantiles use the records with a recorded duration.}
\label{tab:trace-distribution}
\small
\input{tables/trace-quantiles.tex}
\end{table*}

The primary calibration tests 2,048/4,096/8,192-token chunked prefill and 16/24 tool leases. It chooses the fastest qualifying setting on matched work, or the setting with the largest weaker-order timely count when every setting falls short. The replay uses the common 4,096-token prefill limit and the respective tool leases; the CPU-offload comparator uses the common limit. Across the 4,096-token setting and the 2,048/8,192-token native alternatives, the APC means are 112.22, 118.07, and 111.55\,s with 4, 5, and 2 timely workflows per order. The FP8 KV trial increases available slots but changes generated tokens, so paired comparisons use BF16 and verify prompts, output token IDs, and tool reports; fourteen of 30 calibration pairs match all three.

\subsection{Timing-bound re-scoring}
\label{sec:app-bounds}

\begin{figure*}[t]\centering
\includegraphics[width=\textwidth]{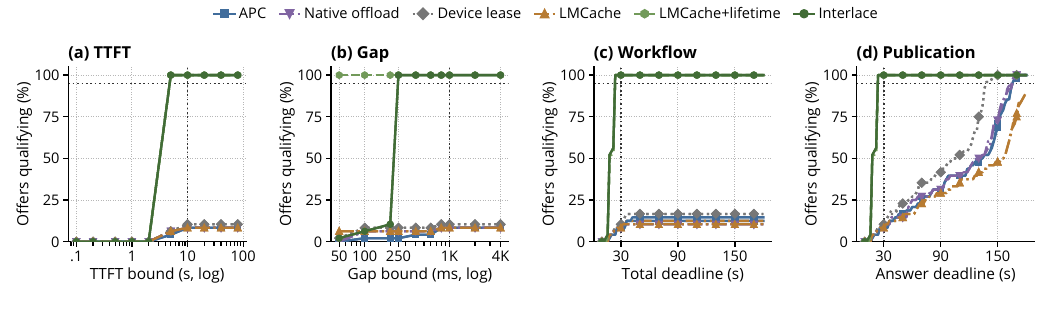}
\caption{Attainment sensitivity within the original paired executions. (a-c) Vary one bound with the remaining bounds fixed. (d) Score final publication by a single deadline. All 48 offers remain in each order. Dotted lines indicate nominal objectives.}
\label{fig:app-slo}
\end{figure*}

Figure~\ref{fig:app-slo} re-scores the recorded offers, varying one bound at a time; the final-publication curve applies a single bound to the time to final answer. The raw timestamps give 136 over-limit publication gaps in each selected order, all between two text publications, and each includes more than 50\,ms in a single \texttt{engine.step()} call. Forty-six distinct steps account for the over-limit intervals, and as many as three streams accrue a gap on the same step; the largest gaps are 245.9 and 246.2\,ms. None of the terminal intervals from last text to completion crosses 50\,ms. LMCache+lifetime stays within 49.6\,ms, and a separate replay with 24 tool leases per system gives the same 1/48 versus 48/48 attainment in each order. With the selected tool limits (16 for the private connector, 24 for the port), the mean summed TTFT over the three calls is 8.05\,s for the private connector and 8.69\,s for the port, and mean time after first text is 1.83 versus 1.30\,s; the phases offset one another in the workflow total.

\subsection{Measurement definitions}

P95 uses the nearest rank within each execution order, and an envelope uses the weaker-order attainment. Finite-cohort timely throughput divides timely completions by elapsed time through drain. The recorded device capacity is the initialized KV token capacity after engine allocation; host reservation is the backing arena size; the live-payload measure counts occupied cache bytes; the process-memory integral includes the engine, tools, cache, and the rest of the process. Logical demand includes queued workflows until the completion barrier. The return-aligned measure sums initial histories whose prefill has completed and whose workflow is still live when the return arrives.

\section{Extended Service Measurements}
\label{sec:app-service}

\subsection{Device-budget sweep}
\label{sec:app-device}

Table~\ref{tab:device} gives per-order results for the device budgets of Section~\ref{sec:eval-regime}, with host and tool costs on the same service clock.

\begin{table*}[t]\centering
\caption{C550 device-budget sweep at 0.25 workflows/s, 48 offers per row and 16\,GiB host budget where used. F/R are the two orders. CPU core time includes tools.}
\label{tab:device}
\small\setlength{\tabcolsep}{4pt}
\input{tables/device-pairs.tex}
\end{table*}

\subsection{Host budget, sources, and rate}
\label{sec:app-capacity}

Table~\ref{tab:host} reports the host-budget interventions, Table~\ref{tab:sources} the admitted source counts and peaks, Table~\ref{tab:rate} the arrival-rate interventions, and Table~\ref{tab:frontier} the finite-cohort envelopes. Together they define the capacity boundaries of Section~\ref{sec:eval-regime}. The selective trigger uses the observed live demand at the decision, and partial sources store a verified whole-page prefix that fits the remaining budget.

\begin{table*}[t]\centering
\caption{Host-budget interventions at 12.58\,GiB device KV and 0.25 workflows/s. $\dagger$ marks unequal generated work. Fixed-half stores the leading half of each source, rounded down to whole pages. Partial retries with smaller extents on allocation failure.}
\label{tab:host}
\small\setlength{\tabcolsep}{4pt}
\input{tables/host-pairs.tex}
\end{table*}
\begin{table*}[t]\centering
\caption{Source admissions and peaks from the forward order, together with paired latency, attainment, and restores. Partial sources store a verified whole-page prefix that fits the remaining budget. Peak is the allocator high-water mark.}
\label{tab:sources}
\small\setlength{\tabcolsep}{4pt}
\input{tables/source-admission.tex}
\end{table*}

\begin{table*}[t]\centering
\caption{Arrival-rate interventions at 12.58\,GiB device and 12\,GiB host KV. Each row uses the joint objective under the deferred profile with 48 offers per order.}
\label{tab:rate}
\small\setlength{\tabcolsep}{4pt}
\input{tables/rate-pairs.tex}
\end{table*}

\begin{table}[t]\centering
\caption{Finite-cohort envelopes. Timely counts use the weaker order. Each envelope is selected on its own objective, so its fastest mean can come from a configuration with lower attainment.}
\label{tab:frontier}
\small\setlength{\tabcolsep}{3pt}
\input{tables/frontier.tex}
\end{table}

\subsection{Restore-path details}
\label{sec:app-restore}

Table~\ref{tab:export} reports host submission and service clocks for the export variants. At 1.0 workflow/s, pinning export metadata reduces asynchronous host submission from 10.102 to 0.021\,s, while mean publication moves from 21.147 to 20.916\,s. In a prepared restoration probe, 99.50-99.67\% of the profiled call is device transfer; lookup and host metadata take 0.11-0.16\,ms, with an effective prepared transfer rate of 35.2\,GB/s.

\begin{table*}[t]\centering
\caption{Paired export variants under the same 1.0/s service. For blocking export the submission clock includes the download; the asynchronous variants end that clock when host control returns.}
\label{tab:export}
\small\setlength{\tabcolsep}{4pt}
\input{tables/export.tex}
\end{table*}

A separate four-workflow graph comparison measures native execution at 3.113\,s, full-graph blocking restoration at 3.953\,s, piecewise blocking at 4.234\,s, and piecewise asynchronous at 3.836\,s. Overlap saves 0.398\,s within the piecewise path, and full-graph restoration adds 0.840\,s to native completion for this cohort, including all effects of the restore path. Table~\ref{tab:transport-replica} isolates the copy path with medians over 3 complete 32K restores per order for the original path and 42 for pinned chunks.

\begin{table*}[t]\centering
\caption{Copy-path control on the second C550 with retirement enabled in both LMCache rows, 91,616 device slots, and 16\,GiB host KV. Rest. is the median complete 32K restore. Table~\ref{tab:transport-factorial} uses a separate paired replay.}
\label{tab:transport-replica}
\small
\input{tables/transport-replica.tex}
\end{table*}

The original reverse pinned-stock row hit a shutdown assertion; a clean repeat supplies both reverse pinned rows of the factorial, and its per-layer rows come from the original crossed block. All paired rows match inputs, tool work, and model outputs.

\begin{table*}[t]\centering
\caption{Second C550 host, crossed restore and retirement policies. Each order offers 48 workflows. The pinned reverse pair is the clean repeat. The preceding table measures restore time in a separate experiment with retirement enabled.}
\label{tab:transport-factorial}
\small
\input{tables/transport-factorial.tex}
\end{table*}

\section{Mechanism Validation}
\label{sec:app-attribution}

\subsection{Per-offer accounting}

Table~\ref{tab:feedback-wave} groups offers of the same-path LMCache pair into three blocks of 16 workflows and 32 returns. After the first 16 offers, stock records zero host restores for the remaining 64 returns per order while the port keeps restoring histories. Uncovered counts the initial tokens absent from both device credits and completed loads; the 1K cold column is the median TTFT for eight calls per order. The other counts agree across orders.

\begin{table*}[t]\centering\small
\caption{Same-path LMCache, groups of 16 workflows and 32 returns per order. Uncovered counts the initial tokens absent from device credits and completed loads. The 1K cold column is median TTFT for eight calls per order. Other counts agree across orders.}
\label{tab:feedback-wave}
\setlength{\tabcolsep}{3pt}
\input{tables/feedback-offer-groups.tex}
\end{table*}

The worked example in Section~\ref{sec:eval-port} joins the first lookup and the completed retrieval by workflow and turn: the lookup reports how much of the prefix is resident at each tier, the completed retrieval gives the tokens that actually move, and later lookup attempts remain events within the same call. For the private connector, summing allocated bytes over all sources alive at a given time reconstructs the 13.9087\,GiB allocator high water at byte granularity; the independent resident reference comes from workflow lifetimes regardless of allocation. Reservation, live payload, and logical demand answer distinct questions about the arena, the histories it contains, and the histories that could compete for it.

\subsection{Release versus deletion}
\label{app:reclamation}

We replay the two recorded resident schedules against the unchanged CPU-manager and LRU class bodies from TokenCake's public vLLM-0.22 migration~\cite{tokencakecode}. The harness supplies complete live-owner information: after prefill it stores and protects the initial pages, it queries them at each return, and at workflow end it releases protection. The allocation-time variant leaves eligible blocks in the cache until an allocation needs them; the immediate variant deletes eligible blocks after release. Both receive the same fixed-size blocks, events, and capacities. These are cache operations without a model or simulated service time. Table~\ref{tab:release-timing} gives admissions, live-return hits, and residual occupancy. A surviving shared owner and a private read in flight exercise the two protection conditions. The source archive includes the fixed schedules, unchanged manager class bodies, and checked event outputs.

\begin{table}[t]\centering\small
\caption{Equal-protection manager replay. The admission and hit counts are identical in both policies and both orders. The last two columns count eligible blocks still in the cache at drain. Immediate deletion frees them during the run, leaving zero at drain.}
\label{tab:release-timing}
\setlength{\tabcolsep}{3pt}
\input{tables/release-timing-main.tex}
\end{table}

\subsection{Safety with shared prefixes}

An independent C550 functionality check uses four workflows and three model calls per workflow per order, with a 91,616-slot device pool and a 16\,GiB host pool. The three compared methods match prompts, model outputs, and tool reports. LMCache with retirement preserves eight shared keys in each order, and the checks exercise serialized retirement and model correctness with a live co-owner.

\section{Cross-Platform Details}
\label{sec:app-platforms}

\subsection{Ascend}
\label{sec:app-ascend}

The Ascend experiments use Qwen3-14B BF16 on one NPU, 32 service CPU cores, and a 2,048-token prefill budget. The 48-workflow cohorts alternate 1K/32K histories at 0.125 workflows/s. The retirement port derives the ended keys and the keys of observed live prompts and invokes non-forced deletion in LMCache's multiprocessing backend, leaving the installed model and transport in place. All offered calls in Table~\ref{tab:ascend} match natural-EOS outputs, prompts, and tool reports within each block.

\begin{table}[t]\centering
\caption{Independent Ascend blocks. The APC rows are native controls. APC-auto uses a larger device pool than the matched-pool APC row. The 11\,GiB holdout uses each system's calibrated eviction trigger and uses different inputs and a different node from the 15\,GiB experiment.}
\label{tab:ascend}
\small\setlength{\tabcolsep}{3pt}
\input{tables/ascend-orders.tex}
\end{table}

At 11\,GiB, the triggers are 0.80 for stock and 0.95 for the port, selected independently as described in Section~\ref{sec:eval-platforms}. Over the 24 long-workflow second returns, forward stock lacks at least 2,334 of 6,144 initial-history keys at lookup. The port performs 69 host retrievals per order, versus 24 for stock; CPU time drops by about 4\%, and process DRAM integrals are close, near 8,900\,GiB-s. A separate low-rate, wide-pool native pilot reaches 99.24\% return coverage and meets every call bound, yet eleven of its 24 workflows exceed the workflow deadline.

A separate 48-workflow cohort compares the two LMCache policies at two documented eviction triggers, with 11\,GiB of host KV and matched Qwen3-14B work. At 0.95, restored tokens rise from 73,344 to 190,848 in the forward order and from 48,640 to 161,152 in reverse, and mean publication declines from 222.17 to 213.60\,s and from 229.41 to 214.21\,s. At 0.95 both policies make 0/48 timely in both orders; at 0.80, stock serves 1/48 per order and retirement serves 1/48 and 0/48.

\subsection{AMD and competing designs}
\label{sec:app-amd}

The ROCm vLLM service uses Qwen3-8B BF16 on one R9600D, 32 cores (8 engine and 24 tool), 16\,GiB host KV, and the automatic KV pool at a 92\% device budget. The Poisson trace offers 48 alternating 1K/16K workflows at nominal rate 0.125/s; the first and last offers are 294.19\,s apart. Each workflow makes three factual, natural-EOS calls and runs two tools, and across five configurations and two orders the prompts, tokens, outputs, and tools match on all 1,440 calls. The automatic pool changes across orders for stock, while the retirement port uses 97,424 slots in both orders. Of the port's 109\,s increase between orders, 108.6\,s lies in model-call response and 0.39\,s in tool time. Initial calls account for most misses even with the pools matched in reverse. Table~\ref{tab:amd} gives both orders of the complete service.

\begin{table*}[t]\centering
\caption{Both orders of the complete AMD service. Native rows are controls for attention backend and prefill budget. All configurations make 1/48 timely in both orders.}
\label{tab:amd}
\small\setlength{\tabcolsep}{4pt}
\input{tables/amd-orders.tex}
\end{table*}

\begin{table*}[t]\centering
\caption{Information and ownership across cache policies. The TokenCake row ($^\dagger$) describes the public vLLM-0.22 migration. The host idle timer ages host copies. The device lease protects device pages while a workflow is live, subject to its time and capacity limits.}
\label{tab:app-mechanisms}
\footnotesize\setlength{\tabcolsep}{3pt}
\input{tables/mechanisms.tex}
\end{table*}

Table~\ref{tab:app-mechanisms} compares the information and ownership rules of the policies we evaluate. The published TokenCake comparison uses the vLLM-0.22 migration at revision \texttt{1901ebf31fdf}, built with its HIP extensions against Torch 2.11 and ROCm 7.2. We supply its documented linear workflow and actual tool-start and tool-end events. The predictor runs with its published defaults and, in a separate configuration, the documented six-second estimate chosen from earlier native observations; the deployment uses configuration parameters for the budget and workload, including the original policy-disabled mode as a control. The ROCm port and tool-event wiring retain the released kernels, scheduler, and offload manager. The device pool contains 21,840 token slots and occupies 3.00\,GiB; all methods share four engine cores, four tool cores, and a 96\,GiB process memory limit, with a maximum context of 16,896 tokens, a 2,048-token prefill budget, and at most eight sequences. Each block offers 16 workflows at 0.125/s with alternating private 1K/16K histories, one initial token, 8/64 tokens per return, and two real tool rounds, and work signatures match on all 48 calls per order and method. The first host budget is 8\,GiB; to set the independent 6\,GiB comparison, a resident control with a 5\,GiB device pool measures 4.78125\,GiB of logical live initial histories, and multiplying by 1.25 and rounding up gives the budget. Each block uses different private prefixes, and LMCache-derived methods share the same layout and shutdown compatibility fixes, including joining the ZMQ reader before socket close. The host idle timer refreshes keys on insertion and host hits, and a device hit can leave the timestamp unchanged; the 6 and 13\,s horizons come from adjacent-call durations, while first-to-final dispatch in the resident calibration can span 21.44\,s.

Table~\ref{tab:closest-service-pairs} records matched schedules for the released predictor and duration estimate; Appendix~\ref{app:reclamation} instead supplies the same live-owner information to both reclamation policies.

\begin{table*}[t]\centering
\caption{All paired AMD TokenCake and timer rows. Counts are out of 16. CPU is mean whole-cohort work, including tools. Ratios and outcome comparisons use the same block.}
\label{tab:closest-service-pairs}
\footnotesize\setlength{\tabcolsep}{3pt}
\input{tables/closest-service-analysis.tex}
\end{table*}

We use the authors' combined KVFlow and ScaleSim source at revision \texttt{7ef897eaedc1}~\cite{kvflow,scalesim}. A compatibility build enables gfx1201 and adapts the required ROCm interfaces. The baseline keeps its published hold, prefetch, and eviction policies; it uses Triton, two LoRA slots, and no task adapters. The driver supplies the known linear graph and advances invocation distance for workflows already offered, and supplies no future arrival or realized wait. The archived inspection records the original build's gfx restriction and the missing host-transfer bindings on the unqualified NPU path; the snapshot carries no separate tag for the original paper artifact, and the AMD service results use the qualified ROCm build. The first comparison uses a common HTTP publication boundary with a 5,367,398,400-byte device KV payload, 9,000,000,000 host bytes, and 16 workflows; the methods execute identical causal inputs, model outputs, and tools, with device pools matched by payload and host allocation granularity differing across engines. KVFlow plus ScaleSim qualifies all workflows at about 19.64\,s, while LMCache+lifetime averages 29.47\,s and qualifies 3 and 6. The within-system test then replaces that engine's cross-runtime control with its own lifetime port; both configurations use the same 36,400-token device pool and 6,000,000,000-byte host budget, with 48 workflows in each order. Table~\ref{tab:kvflow-pairs} reports both blocks. The port tracks live request histories in the radix cache and reclaims eligible host-only entries when their workflow ends, and both versions qualify all 48 around 19.84\,s. In the latter experiment every return has complete initial-history coverage in both versions; the API's cached-token count measures covered work across both tiers, the retirement port releases the equivalent of 72,600 tokens per order, and the peak logical private initial set after completed prefills is 4.64\,GiB, within the 5\,GiB device payload.

\begin{table*}[t]\centering
\caption{Two AMD experiments with the published KVFlow plus ScaleSim engine. The 16-offer block compares full engines. The 48-offer block holds the engine and data path fixed. Counts report joint objective attainment for both orders.}
\label{tab:kvflow-pairs}
\small
\input{tables/kvflow-pairs.tex}
\end{table*}

\subsection{H20}
\label{sec:app-h20}

The H20 experiment runs Qwen3-8B BF16 with vLLM 0.25.1 and LMCache 0.5.6 on one GPU. Twelve physical cores share the engine and the tools. Fixed methods use 91,616 or 137,600 device KV slots. The local LMCache controls use a common 16\,GiB host budget and connector V3 with the documented Torch fallback. Tool reports enter subsequent calls under a fixed graph and output lengths. In the slower order with retirement enabled at 137,600 slots, a 32K return becomes ready 2.17\,s later and overlaps a cold prefill; its lookup leaves part of the prefix to recompute, and the timestamps locate the overlap and partial hit. Table~\ref{tab:h20-orders} gives the matched per-order results.

\begin{table*}[t]\centering\small
\caption{Matched H20 service with 48 offers per order at 0.25 workflows/s. Mean and P95 use workflow publication. The joint objective includes tool work and retirement. The larger automatically allocated APC pool is a separate deployment reference.}
\label{tab:h20-orders}
\input{tables/h20-orders.tex}
\end{table*}

The two Poisson cohorts each offer 200 workflows at nominal 0.125/s using different seeds; within each cohort the trajectory is shared. The port lowers stock publication means from 132.3/275.3 to 122.0/251.4\,s while attainment moves from 46/24 to 47/24, native CPU offload attains 163/75, and APC with its larger automatic pool reaches 183/187 against the required 190. External CPU metering makes the reverse tight-pool APC row diagnostic, which is why the main table omits the 200-offer APC comparison. In a separate 12\,s tool-wait block, native CPU offload makes 48/48 timely in both orders and the port makes 24/48, because the extra wait leaves less time to restore and process any uncovered suffix. In the reconstructed growing-history cohort, injected waits alone put six workflows outside the deadline, and the 24\,GiB host run differs in generated tokens.

\section{Growing Histories and CPU-Resident Execution}
\label{sec:app-alternatives}

\subsection{History acquired after the first model call}

Growth limits how much an initial source can restore. The public branching-DAG experiment uses 27 model calls per trajectory; at 24 concurrent trajectories, 127 of 648 candidate inputs agree exactly with native because subsequent prompts depend on earlier generated text. The initial-history backup supplies 21\% of returning tokens. Growing suffixes are outside the immutable initial source, while LMCache can retrieve chunks built during later calls, so the comparison measures coverage on the observed trajectories. A latency comparison requires the whole trajectory to match; the public-wait transfer instead fixes those causal inputs and varies the time away from the model.

\subsection{Computing with CPU-resident histories}
\label{sec:app-cpu}

On Llama-2-7B FP16 with four requests, the NEO OpenMP setting~\cite{neo} \texttt{OMP\_WAIT\_POLICY=PASSIVE} reduces CPU/GPU completion time from 8.398 to 2.739\,s and CPU use from 63.34 to 10.73 core-seconds; GPU-only NEO changes by less than 0.4\%. Under the controlled wait setting, native vLLM takes 0.875\,s, GPU-only NEO 0.954\,s, serial cooperation 2.525\,s, and overlap 2.737\,s. In the service run with 97-99.6\% pool occupancy, burst48 attainment is 29/48 for native vLLM and 19/48 for adaptive NEO; flow48 reaches 48/48 and 31/48. Adaptive placement trades six first-text violations for 19 gap violations against GPU-only NEO, and its maximum gap is 9.403\,s versus native vLLM's 0.185\,s.

FlexGen~\cite{flexgen} is qualified on uncompressed FP16 OPT-1.3B with 96 offline offers. Matched warm repetitions take 0.405/0.407\,s on the device route, 1.093/1.080\,s with host transfer, 1.045/1.044\,s with serial CPU work, and 1.259/1.264\,s with overlap; cold initialization is recorded separately. Exact CPU attention rereads history across decode steps and shares cores with tools, so CPU-resident execution remains an alternative to device restoration.

%% file: tables/trace-quantiles.tex
\begin{tabular}{@{}lrrrrr@{}}
\toprule
\textbf{Quantity} & \textbf{Observations} & \textbf{P10} & \textbf{Median} & \textbf{P90} & \textbf{P99} \\
\midrule
Input tokens & 357161 & 38,904.00 & 124,018.00 & 256,767.00 & 822,887.80 \\
Prior-prefix tokens & 357161 & 29,222.00 & 118,656.00 & 247,834.00 & 816,617.20 \\
Appended tokens & 357161 & 199.00 & 875.00 & 7,119.00 & 144,684.20 \\
Output tokens & 357161 & 37.00 & 214.00 & 1,169.00 & 5,049.80 \\
Calls per session & 4265 & 1.00 & 17.00 & 157.00 & 1,175.52 \\
Recorded tool wall (s) & 431905 & 0.02 & 0.20 & 8.17 & 180.00 \\
Input $\geq$16K, append $\leq$512 & 114,570 & \multicolumn{4}{r@{}}{32.08\% of 357,161 calls} \\
\bottomrule
\end{tabular}

%% file: tables/device-pairs.tex
\begin{tabular}{@{}llrrrr@{}}
\toprule
\textbf{Setting} & \textbf{System} & \textbf{Mean F / R (s)} & \textbf{P95 F / R (s)} & \textbf{Timely F / R} & \textbf{CPU F / R (core-s)} \\
\midrule
45\% & vLLM APC & 112.35 / 112.14 & 165.56 / 165.50 & 4 / 4 & 1117.0 / 1113.9 \\
45\% & vLLM offload & 110.19 / 110.31 & 164.71 / 164.84 & 4 / 4 & 1136.3 / 1125.7 \\
45\% & Device lease & 92.67 / 92.81 & 137.62 / 137.64 & 5 / 5 & 1085.6 / 1079.4 \\
45\% & LMCache V3 & 125.07 / 125.08 & 183.56 / 184.10 & 4 / 4 & 1160.9 / 1159.4 \\
45\% & LMCache+lifetime & 19.49 / 19.49 & 22.31 / 22.30 & 48 / 48 & 906.8 / 907.0 \\
45\% & \textsc{Interlace} & 19.31 / 19.32 & 22.14 / 22.15 & 48 / 48 & 906.1 / 909.3 \\
55\% & vLLM APC & 18.75 / 18.74 & 21.53 / 21.53 & 48 / 48 & 895.0 / 895.1 \\
55\% & vLLM offload & 18.77 / 18.77 & 21.56 / 21.56 & 48 / 48 & 903.7 / 903.2 \\
55\% & Device lease & 18.74 / 18.75 & 21.53 / 21.53 & 48 / 48 & 895.5 / 895.3 \\
55\% & LMCache V3 & 19.27 / 19.27 & 22.07 / 22.07 & 48 / 48 & 907.1 / 906.8 \\
55\% & LMCache+lifetime & 19.04 / 19.04 & 21.83 / 21.83 & 48 / 48 & 900.7 / 901.1 \\
55\% & \textsc{Interlace} & 18.96 / 18.96 & 21.75 / 21.75 & 48 / 48 & 893.6 / 894.1 \\
70\% & vLLM APC & 18.74 / 18.75 & 21.53 / 21.53 & 48 / 48 & 894.8 / 894.9 \\
70\% & vLLM offload & 18.77 / 18.77 & 21.56 / 21.56 & 48 / 48 & 902.9 / 903.9 \\
70\% & Device lease & 18.75 / 18.75 & 21.53 / 21.53 & 48 / 48 & 894.9 / 895.7 \\
70\% & LMCache V3 & 19.27 / 19.27 & 22.07 / 22.07 & 48 / 48 & 905.0 / 905.7 \\
70\% & LMCache+lifetime & 19.04 / 19.04 & 21.83 / 21.83 & 48 / 48 & 900.8 / 901.6 \\
70\% & \textsc{Interlace} & 18.96 / 18.96 & 21.75 / 21.75 & 48 / 48 & 894.2 / 893.8 \\
\bottomrule
\end{tabular}

%% file: tables/host-pairs.tex
\begin{tabular}{@{}llrrrr@{}}
\toprule
\textbf{Setting} & \textbf{System} & \textbf{Mean F / R (s)} & \textbf{P95 F / R (s)} & \textbf{Timely F / R} & \textbf{CPU F / R (core-s)} \\
\midrule
8 & vLLM APC & 112.43 / 112.13 & 165.73 / 165.53 & 4 / 4 & 1120.5 / 1121.1 \\
8 & LMCache V3 & 129.50 / 129.50 & 189.86 / 189.89 & 4 / 4 & 1171.3 / 1169.9 \\
8 & LMCache+lifetime & 129.78 / 129.84 & 190.37 / 190.46 & 4 / 4 & 1169.0 / 1173.5 \\
8 & \textsc{Interlace} & 92.14 / 92.60 & 138.04 / 137.87 & 5 / 5 & 1078.7 / 1083.6 \\
8 & \textsc{Interlace}-half & 89.80 / 89.79 & 135.93 / 135.92 & 6 / 6 & 1075.1 / 1074.8 \\
8 & \textsc{\textsc{Interlace}-P} & 82.92 / 82.26 & 129.75 / 130.21 & 7 / 7 & 1070.2 / 1064.1 \\
12 & vLLM APC & 112.13 / 112.39 & 165.53 / 165.67 & 4 / 4 & 1120.5 / 1121.6 \\
12 & LMCache V3$^\dagger$ & 129.35 / 129.28 & 189.77 / 189.67 & 4 / 4 & 1164.9 / 1161.4 \\
12 & LMCache+lifetime$^\dagger$ & 129.57 / 129.03 & 190.08 / 189.67 & 4 / 4 & 1172.1 / 1172.2 \\
12 & \textsc{Interlace} & 61.88 / 62.08 & 102.53 / 102.50 & 10 / 10 & 1013.0 / 1014.0 \\
12 & \textsc{Interlace}-half & 79.74 / 79.73 & 120.52 / 120.49 & 6 / 6 & 1046.2 / 1049.9 \\
12 & \textsc{\textsc{Interlace}-P} & 44.07 / 44.17 & 76.60 / 76.72 & 15 / 15 & 985.3 / 984.5 \\
\bottomrule
\end{tabular}

%% file: tables/source-admission.tex
\begin{tabular}{@{}rlrrrrrrr@{}}
\toprule
\textbf{Host} & \textbf{Policy} & \textbf{Mean (s)} & \textbf{Timely F/R} & \textbf{Stored} & \textbf{Declined} & \textbf{Shortened} & \textbf{Peak GiB} & \textbf{Restores F/R} \\
\midrule
16 & always & 19.31 & 48 / 48 & 48 & 0 & 0 & 13.91 & 91 / 91 \\
12 & always & 61.98 & 10 / 10 & 34 & 14 & 0 & 9.96 & 64 / 64 \\
12 & half & 79.73 & 6 / 6 & 42 & 6 & 0 & 11.78 & 78 / 78 \\
12 & partial & 44.12 & 15 / 15 & 47 & 1 & 19 & 12.00 & 90 / 90 \\
8 & always & 92.37 & 5 / 5 & 28 & 20 & 0 & 5.88 & 52 / 52 \\
8 & partial & 82.59 & 7 / 7 & 36 & 12 & 19 & 8.00 & 67 / 57 \\
\bottomrule
\end{tabular}

%% file: tables/rate-pairs.tex
\begin{tabular}{@{}llrrrr@{}}
\toprule
\textbf{Setting} & \textbf{System} & \textbf{Mean F / R (s)} & \textbf{P95 F / R (s)} & \textbf{Timely F / R} & \textbf{CPU F / R (core-s)} \\
\midrule
0.125 & vLLM APC & 13.81 / 13.81 & 15.43 / 15.44 & 48 / 48 & 1204.9 / 1204.1 \\
0.125 & LMCache V3 & 14.10 / 14.10 & 15.74 / 15.73 & 48 / 48 & 1212.0 / 1212.8 \\
0.125 & LMCache+lifetime & 14.09 / 14.10 & 15.73 / 15.77 & 48 / 48 & 1211.8 / 1211.9 \\
0.125 & \textsc{\textsc{Interlace}-P} & 13.92 / 13.93 & 15.44 / 15.46 & 48 / 48 & 1207.1 / 1206.0 \\
0.1875 & vLLM APC & 12.76 / 12.77 & 15.90 / 15.91 & 48 / 48 & 996.1 / 996.0 \\
0.1875 & LMCache V3 & 13.06 / 13.06 & 16.22 / 16.22 & 48 / 48 & 1002.6 / 1003.0 \\
0.1875 & LMCache+lifetime & 13.05 / 13.04 & 16.21 / 16.21 & 48 / 48 & 1003.2 / 1003.5 \\
0.1875 & \textsc{\textsc{Interlace}-P} & 12.97 / 12.97 & 16.16 / 16.15 & 48 / 48 & 997.3 / 996.9 \\
\bottomrule
\end{tabular}

%% file: tables/frontier.tex
\begin{tabular}{@{}lrrrr@{}}
\toprule
\textbf{Family} & \textbf{Rate} & \textbf{Interactive} & \textbf{Deferred} & \textbf{Fastest mean (s)} \\
\midrule
vLLM APC & 0.9 & 48 & 48 & 15.694 \\
vLLM APC & 0.925 & 48 & 48 & 16.749 \\
vLLM APC & 0.95 & 48 & 48 & 16.881 \\
vLLM APC & 0.975 & 28 & 48 & 17.568 \\
LMCache V3 & 0.9 & 32 & 48 & 17.217 \\
LMCache V3 & 0.925 & 28 & 48 & 18.059 \\
LMCache V3 & 0.95 & 21 & 44 & 19.237 \\
LMCache V3 & 0.975 & 15 & 38 & 20.440 \\
\textsc{Interlace} & 0.9 & 48 & 48 & 16.734 \\
\textsc{Interlace} & 0.925 & 45 & 48 & 17.463 \\
\textsc{Interlace} & 0.95 & 40 & 46 & 18.059 \\
\textsc{Interlace} & 0.975 & 27 & 39 & 19.222 \\
\bottomrule
\end{tabular}

%% file: tables/export.tex
\begin{tabular}{@{}lrrrrr@{}}
\toprule
\textbf{Implementation} & \textbf{Submission (s)} & \textbf{Mean (s)} & \textbf{P95 (s)} & \textbf{Timely F/R} & \textbf{Max gap (s)} \\
\midrule
Block & 10.4414 & 21.341 & 35.662 & 37 / 35 & 1.000 \\
Async & 10.1020 & 21.147 & 35.522 & 37 / 37 & 0.953 \\
Pinned & 0.0213 & 20.916 & 35.067 & 38 / 37 & 0.875 \\
\bottomrule
\end{tabular}

%% file: tables/transport-replica.tex
\begin{tabular}{@{}lrrrr@{}}\toprule
\textbf{Method} & \textbf{Mean F/R (s)} & \textbf{P95 F/R (s)} & \textbf{Timely F/R} & \textbf{Rest. F/R (s)} \\
\midrule
vLLM APC & 115.38 / 115.40 & 166.25 / 166.33 & 4 / 4 & - \\
Device lease & 96.88 / 97.52 & 143.65 / 146.19 & 5 / 5 & - \\
LMCache+lifetime & 138.32 / 139.11 & 206.28 / 206.75 & 4 / 4 & 2.135 / 2.145 \\
LMCache+lifetime, pinned H2D & 20.39 / 20.39 & 23.55 / 23.55 & 48 / 48 & 0.234 / 0.232 \\
\bottomrule\end{tabular}

%% file: tables/transport-factorial.tex
\begin{tabular}{@{}lrrrr@{}}\toprule
\textbf{Method} & \textbf{Mean F/R (s)} & \textbf{P95 F/R (s)} & \textbf{Timely F/R} & \textbf{Restored tokens F/R} \\
\midrule
vLLM APC & 115.44 / 115.32 & 166.37 / 166.14 & 4 / 4 & 0 / 0 \\
Native CPU offload & 110.78 / 110.78 & 164.02 / 164.02 & 4 / 4 & 0 / 0 \\
Device lease & 96.79 / 96.81 & 143.50 / 143.53 & 5 / 5 & 0 / 0 \\
Stock LMCache, original & 145.40 / 144.71 & 211.15 / 210.64 & 4 / 4 & 39168 / 39168 \\
Retirement, original & 138.03 / 135.03 & 205.92 / 200.60 & 4 / 4 & 141824 / 173824 \\
Stock LMCache, pinned & 145.64 / 145.32 & 210.41 / 209.93 & 4 / 4 & 39168 / 39168 \\
Retirement, pinned & 20.39 / 20.39 & 23.54 / 23.55 & 48 / 48 & 1460736 / 1460736 \\
\bottomrule\end{tabular}

%% file: tables/feedback-offer-groups.tex
\begin{tabular*}{\textwidth}{@{\extracolsep{\fill}}lrrrrrrrr@{}}\toprule
 & \multicolumn{4}{c}{Stock LMCache} & \multicolumn{4}{c}{LMCache with retirement} \\
\cmidrule(lr){2-5}\cmidrule(l){6-9}
\textbf{Offers} & \textbf{Uncovered (K)} & \textbf{Restores} & \textbf{1K cold (s)} & \textbf{Timely} & \textbf{Uncovered (K)} & \textbf{Restores} & \textbf{1K cold (s)} & \textbf{Timely} \\
\midrule
1-16 & 419.1 & 8 & 4.53/4.54 & 4 & 0.0 & 28 & 0.95/0.95 & 16 \\
17-32 & 540.7 & 0 & 28.43/28.56 & 0 & 0.0 & 32 & 1.10/1.10 & 16 \\
33-48 & 540.7 & 0 & 49.57/49.71 & 0 & 0.0 & 31 & 1.10/1.10 & 16 \\
\bottomrule
\end{tabular*}

%% file: tables/release-timing-main.tex
\begin{tabular}{@{}rrrrr@{}}
\toprule
\textbf{GiB} & \textbf{Admitted} & \textbf{Hit blocks} & \textbf{Demand end} & \textbf{Immediate end} \\
\midrule
8 & 32 & 35,840 & 3,640 & 0 \\
12 & 40 & 68,608 & 5,461 & 0 \\
16 & 48 & 101,376 & 7,281 & 0 \\
24 & 48 & 101,376 & 10,922 & 0 \\
\bottomrule
\end{tabular}

%% file: tables/ascend-orders.tex
\begin{tabular}{@{}rlrr@{}}
\toprule
\textbf{Host GiB} & \textbf{System (execution order)} & \textbf{Mean (s)} & \textbf{Timely / 48} \\
\midrule
15 & native-auto & 19.089 & 48 \\
15 & native & 52.813 & 17 \\
15 & stock & 19.334 & 48 \\
15 & lifetime & 19.346 & 48 \\
15 & lifetime & 19.342 & 48 \\
15 & stock & 19.323 & 48 \\
15 & native & 56.950 & 14 \\
15 & native-auto & 19.090 & 48 \\
11 & stock & 28.961 & 27 \\
11 & lifetime & 19.917 & 48 \\
11 & lifetime & 19.878 & 48 \\
11 & stock & 28.850 & 27 \\
\bottomrule
\end{tabular}

%% file: tables/amd-orders.tex
\begin{tabular}{@{}lrrrr@{}}
\toprule
\textbf{System} & \textbf{Mean F/R (s)} & \textbf{P95 F/R (s)} & \textbf{Device slots F/R} & \textbf{CPU F/R (core-s)} \\
\midrule
ROCm 1024 & 315.65 / 318.93 & 439.21 / 440.98 & 97424 / 97424 & 1624.2 / 1633.1 \\
Triton 1024 & 310.86 / 284.11 & 444.10 / 398.27 & 97424 / 97424 & 1741.1 / 1537.4 \\
ROCm 8192 & 557.46 / 542.09 & 665.46 / 651.99 & 92368 / 92368 & 2026.8 / 1999.7 \\
LMCache & 279.50 / 275.69 & 396.48 / 391.80 & 81408 / 97424 & 1509.6 / 1491.1 \\
+lifetime & 197.52 / 306.51 & 309.46 / 419.63 & 97424 / 97424 & 1285.2 / 1516.4 \\
\bottomrule
\end{tabular}

%% file: tables/mechanisms.tex
\begin{tabular}{@{}>{\raggedright\arraybackslash}p{1.35cm}>{\raggedright\arraybackslash}p{2.65cm}>{\raggedright\arraybackslash}p{1.0cm}>{\raggedright\arraybackslash}p{2.5cm}>{\raggedright\arraybackslash}p{3.0cm}>{\raggedright\arraybackslash}p{2.45cm}>{\raggedright\arraybackslash}p{2.2cm}@{}}\toprule
\textbf{System} & \textbf{Application signal / timing} & \textbf{Tier} & \textbf{Paused-state protection} & \textbf{Release and physical reclamation} & \textbf{Shared prefixes} & \textbf{Evidence scope} \\
\midrule
vLLM APC & Token identity; observed requests & Device & Request references; idle blocks evictable & Request end releases references; capacity eviction & Hash-matched blocks & Serving engine~\cite{vllm}\\
Stock\newline LMCache & Token identity; observed accesses & Host & Transfer references; idle chunks evictable & Access references end; LRU/watermark eviction & Content-addressed chunks & Complete service here~\cite{lmcache}\\
KVFlow + ScaleSim & Agent graph; predicted invocation distance & Device + host & Priority, hold and prefetch & Device priorities; host evicts by recency on the measured path & Shared radix nodes & Published serving; combined engine on AMD here~\cite{kvflow,scalesim}\\
TokenCake & Observed tool events; estimated duration & Device + host & Reservations; retained offload references & Stall end/deadline releases references; allocation evicts$^\dagger$ & Shared-key references$^\dagger$ & Public migration: serving and manager replay here~\cite{tokencake,tokencakecode}\\
KVTether & Message and context events, including termination & Multiple tiers & State priorities and suspended-entry eviction order & Expired ranges reclaimed before live ranges. In-flight use fences release & Strongest live state among mapped contexts & Real inference replay with recorded waits~\cite{kvtether}\\
Storage View & Session identity and completion & Storage & Session-scoped retention in replay & Reclaim ended private state & Private/shared reuse classes & Storage traces~\cite{storageview}\\
Requests to Sessions & Session ID, mutation, and completion & Storage model & TTL and simulated lifetime signals & Free invalidated or completed state & Trace-derived prefix reuse & Trace simulation~\cite{fromrequeststosessions}\\
Host idle timer & Observed host access time; fixed horizon & Host & Idle horizon and transfer references & Expiry checked at cache operations & Per-key renewal & Measured service control here\\
\textsc{Interlace} & Observed workflow end, owners, copies & Host & Sources retained; port skips live co-owners (LRU unchanged) & End removes ownership. Live owners or transfers defer deletion & Live co-owners prevent retirement & Serving; same-path policy transplant\\\bottomrule
\end{tabular}

%% file: tables/closest-service-analysis.tex
\begin{tabular}{@{}llrrrrr@{}}\toprule
\textbf{Block} & \textbf{Method} & \textbf{Mean F/R (s)} & \textbf{P95 F/R (s)} & \textbf{Timely F/R} & \textbf{CPU (core-s)} & \textbf{Host hits F/R} \\
\midrule
8 GiB & Native, TC off & 93.13/95.63 & 145.68/147.87 & 1/1 & 651.6 & 0/0\\
8 GiB & TokenCake default & 60.08/60.38 & 123.57/123.98 & 1/1 & 606.2 & 24,528/24,528\\
8 GiB & Stock LMCache & 22.23/22.27 & 27.83/27.86 & 16/16 & 384.7 & 189,136/189,136\\
8 GiB & Idle 6 s & 96.44/96.69 & 149.01/149.40 & 1/1 & 648.9 & 0/0\\
8 GiB & LMCache+lifetime & 22.25/22.24 & 27.83/27.83 & 16/16 & 384.8 & 189,136/189,136\\
\midrule
6 GiB & Native, TC off & 93.14/95.75 & 145.65/148.04 & 1/1 & 651.8 & 0/0\\
6 GiB & TokenCake default & 55.15/60.34 & 122.12/123.96 & 3/1 & 606.8 & 35,408/24,528\\
6 GiB & TokenCake, estimate 6 s & 60.43/60.00 & 124.06/123.47 & 1/1 & 607.3 & 23,760/23,760\\
6 GiB & Stock LMCache & 22.22/22.26 & 27.81/27.84 & 16/16 & 385.0 & 189,136/189,136\\
6 GiB & Idle 6 s & 96.47/97.24 & 149.00/149.29 & 1/1 & 649.5 & 0/0\\
6 GiB & Idle 13 s & 88.79/88.79 & 141.97/142.14 & 3/3 & 632.1 & 15,104/15,104\\
6 GiB & LMCache+lifetime & 22.25/22.22 & 27.84/27.82 & 16/16 & 384.9 & 189,136/189,136\\
\midrule
6 GiB, RPC & Stock LMCache & 22.17/22.25 & 27.78/27.83 & 16/16 & 384.0 & 189,136/189,136\\
6 GiB, RPC & Idle 30 s & 23.05/25.01 & 29.26/42.57 & 14/14 & 394.1 & 189,136/188,096\\
6 GiB, RPC & No-expiry control & 23.12/23.19 & 29.37/29.48 & 14/14 & 386.1 & 189,136/189,136\\
6 GiB, RPC & LMCache+lifetime & 22.24/22.09 & 27.85/27.54 & 16/16 & 388.8 & 189,136/189,136\\
\midrule
6 GiB, native & Stock LMCache & 22.40/22.23 & 28.23/27.82 & 16/16 & 398.0 & 189,136/189,136\\
6 GiB, native & Idle 30 s & 22.22/22.22 & 27.81/27.80 & 16/16 & 384.6 & 189,136/189,136\\
6 GiB, native & No-expiry control & 22.13/22.25 & 27.78/27.82 & 16/16 & 383.8 & 189,136/189,136\\
6 GiB, native & LMCache+lifetime & 22.24/22.23 & 27.84/27.84 & 16/16 & 385.1 & 189,136/189,136\\
\bottomrule\end{tabular}

%% file: tables/kvflow-pairs.tex
\begin{tabular}{@{}llrr@{}}\toprule
\textbf{Comparison} & \textbf{Method} & \textbf{Mean F/R (s)} & \textbf{Timely F/R} \\
\midrule
Cross-engine & vLLM APC & 89.27 / 88.08 & 2 / 2 \\
Cross-engine & Stock LMCache & 38.07 / 41.80 & 4 / 2 \\
Cross-engine & LMCache+lifetime & 29.65 / 29.30 & 3 / 6 \\
Cross-engine & KVFlow + ScaleSim & 19.64 / 19.64 & 16 / 16 \\
\midrule
Same engine & KVFlow + ScaleSim & 19.84 / 19.84 & 48 / 48 \\
Same engine & KVFlow + ScaleSim+lifetime & 19.84 / 19.84 & 48 / 48 \\
\bottomrule\end{tabular}

%% file: tables/h20-orders.tex
\begin{tabular}{@{}llrrr@{}}\toprule
\textbf{Device KV} & \textbf{Method} & \textbf{Mean F/R (s)} & \textbf{P95 F/R (s)} & \textbf{Timely F/R} \\
\midrule
12.58\,GiB & vLLM APC & 192.67 / 192.76 & 269.62 / 269.72 & 3 / 3 \\
12.58\,GiB & Native CPU offload & 184.94 / 184.76 & 263.80 / 263.28 & 3 / 3 \\
12.58\,GiB & Stock LMCache & 232.77 / 236.70 & 321.52 / 325.87 & 3 / 3 \\
12.58\,GiB & LMCache+lifetime & 225.58 / 241.18 & 318.36 / 329.90 & 2 / 2 \\
\midrule
18.90\,GiB & vLLM APC & 20.28 / 20.26 & 22.98 / 22.96 & 48 / 48 \\
18.90\,GiB & Native CPU offload & 20.32 / 20.32 & 23.04 / 23.02 & 48 / 48 \\
18.90\,GiB & Stock LMCache & 202.12 / 200.99 & 304.10 / 303.03 & 4 / 6 \\
18.90\,GiB & LMCache+lifetime & 21.19 / 59.26 & 23.90 / 156.00 & 48 / 28 \\
\midrule
64.95\,GiB & vLLM APC auto & 20.25 / 20.28 & 22.96 / 22.98 & 48 / 48 \\
\bottomrule\end{tabular}

%% file: references.bib
@inproceedings{vllm,
 author={Woosuk Kwon and Zhuohan Li and Siyuan Zhuang and Ying Sheng and Lianmin Zheng and Cody Hao Yu and Joseph E. Gonzalez and Hao Zhang and Ion Stoica},
 title={Efficient Memory Management for Large Language Model Serving with {PagedAttention}},
 booktitle={Proceedings of the 29th Symposium on Operating Systems Principles}, year={2023}, doi={10.1145/3600006.3613165}}

@inproceedings{neo,
 author={Xuanlin Jiang and Yang Zhou and Shiyi Cao and Ion Stoica and Minlan Yu},
 title={{NEO}: Saving {GPU} Memory Crisis with {CPU} Offloading for Online {LLM} Inference},
 booktitle={Proceedings of Machine Learning and Systems}, volume={7}, year={2025},
 url={https://proceedings.mlsys.org/paper_files/paper/2025/hash/66a026c0d17040889b50f0dfa650e5e0-Abstract-Conference.html}}

@inproceedings{flexgen,
 author={Ying Sheng and Lianmin Zheng and Binhang Yuan and Zhuohan Li and Max Ryabinin and Beidi Chen and Percy Liang and Christopher Re and Ion Stoica and Ce Zhang},
 title={{FlexGen}: High-Throughput Generative Inference of Large Language Models with a Single {GPU}},
 booktitle={Proceedings of the 40th International Conference on Machine Learning}, year={2023}, volume={202}, pages={31094-31116},
 url={https://proceedings.mlr.press/v202/sheng23a.html}}

@misc{lmcache,
 author={Yuhan Liu and Yihua Cheng and Jiayi Yao and Yuwei An and Xiaokun Chen and Shaoting Feng and Yuyang Huang and Samuel Shen and Rui Zhang and Kuntai Du and Junchen Jiang},
 title={{LMCache}: An Efficient {KV} Cache Layer for Enterprise-Scale {LLM} Inference},
 year={2025}, howpublished={arXiv:2510.09665v2}, url={https://arxiv.org/abs/2510.09665v2}}

@misc{mori,
 author={Tian Xia and Hanchen Li and Zhifei Li and Xiaokun Chen and Hao Kang and Yifan Qiao and Yi Xu and Ion Stoica},
 title={Idleness is Relative: Exploiting Tool-Call Idle Windows for Offloading in Agentic Systems with {MORI}},
 year={2026}, howpublished={arXiv:2606.00866}, url={https://arxiv.org/abs/2606.00866}}

@misc{tracelab,author={{UW SyFi}},title={{TraceLab}, release v0.0.1},year={2026},url={https://github.com/uw-syfi/TraceLab/releases/tag/v0.0.1}}

@inproceedings{cachedattention,
 author={Bin Gao and Zhuomin He and Puru Sharma and Qingxuan Kang and Djordje Jevdjic and Junbo Deng and Xingkun Yang and Zhou Yu and Pengfei Zuo},
 title={Cost-Efficient Large Language Model Serving for Multi-turn Conversations with {CachedAttention}},
 booktitle={2024 USENIX Annual Technical Conference}, year={2024}, pages={111-126},
 url={https://www.usenix.org/conference/atc24/presentation/gao-bin-cost}}

@inproceedings{mooncake,
 author={Ruoyu Qin and Zheming Li and Weiran He and Jialei Cui and Feng Ren and Mingxing Zhang and Yongwei Wu and Weimin Zheng and Xinran Xu},
 title={{Mooncake}: Trading More Storage for Less Computation - A {KVCache}-centric Architecture for Serving {LLM} Chatbot},
 booktitle={23rd USENIX Conference on File and Storage Technologies}, year={2025}, pages={155-170},
 url={https://www.usenix.org/conference/fast25/presentation/qin}}

@inproceedings{infercept,
 author={Reyna Abhyankar and Zijian He and Vikranth Srivatsa and Hao Zhang and Yiying Zhang},
 title={{InferCept}: Efficient Intercept Support for Augmented Large Language Model Inference},
 booktitle={Proceedings of the 41st International Conference on Machine Learning}, volume={235}, year={2024}, pages={81-95},
 url={https://proceedings.mlr.press/v235/abhyankar24a.html}}

@inproceedings{parrot,
 author={Chaofan Lin and Zhenhua Han and Chengruidong Zhang and Yuqing Yang and Fan Yang and Chen Chen and Lili Qiu},
 title={{Parrot}: Efficient Serving of {LLM}-based Applications with Semantic Variable},
 booktitle={18th USENIX Symposium on Operating Systems Design and Implementation}, year={2024}, pages={929-945},
 url={https://www.usenix.org/conference/osdi24/presentation/lin-chaofan}}

@inproceedings{sarathi,
 author={Amey Agrawal and Nitin Kedia and Ashish Panwar and Jayashree Mohan and Nipun Kwatra and Bhargav Gulavani and Alexey Tumanov and Ramachandran Ramjee},
 title={Taming Throughput-Latency Tradeoff in {LLM} Inference with {Sarathi-Serve}},
 booktitle={18th USENIX Symposium on Operating Systems Design and Implementation}, year={2024}, pages={117-134},
 url={https://www.usenix.org/conference/osdi24/presentation/agrawal}}

@inproceedings{distserve,
 author={Yinmin Zhong and Shengyu Liu and Junda Chen and Jianbo Hu and Yibo Zhu and Xuanzhe Liu and Xin Jin and Hao Zhang},
 title={{DistServe}: Disaggregating Prefill and Decoding for Goodput-optimized Large Language Model Serving},
 booktitle={18th USENIX Symposium on Operating Systems Design and Implementation}, year={2024}, pages={193-210},
 url={https://www.usenix.org/conference/osdi24/presentation/zhong-yinmin}}

@inproceedings{kvflow,
 author={Zaifeng Pan and Ajjkumar Dahyalal Patel and Yipeng Shen and Zhengding Hu and Yue Guan and Wan-Lu Li and Lianhui Qin and Yida Wang and Yufei Ding},
 title={{KVFlow}: Efficient Prefix Caching for Accelerating {LLM}-Based Multi-Agent Workflows},
 booktitle={Advances in Neural Information Processing Systems}, volume={38}, year={2025},
 doi={10.52202/085713-4208},
 url={https://proceedings.neurips.cc/paper_files/paper/2025/hash/b7971d31a7d5eb0f1eed2f8f6f368195-Abstract-Conference.html}}

@misc{continuum,
 author={Hanchen Li and Runyuan He and Qiuyang Mang and Qizheng Zhang and Huanzhi Mao and Xiaokun Chen and Hangrui Zhou and Huanchen Zhang and Alvin Cheung and Joseph Gonzalez and Ion Stoica},
 title={{Continuum}: Efficient and Robust Multi-Turn {LLM} Agent Scheduling with {KV} Cache Time-to-Live},
 year={2026}, howpublished={arXiv:2511.02230v7}, url={https://arxiv.org/abs/2511.02230v7}}

@misc{tokencake,
 author={Zhuohang Bian and Feiyang Wu and Zhuoran Li and Teng Ma and Youwei Zhuo},
 title={{TokenCake}: A {KV}-Cache-centric Serving Framework for {LLM}-based Multi-Agent Applications},
 year={2026}, howpublished={arXiv:2510.18586v5}, url={https://arxiv.org/abs/2510.18586v5}}

@inproceedings{sglang,
  author = {Lianmin Zheng and Liangsheng Yin and Zhiqiang Xie and Chuyue Sun and Jeff Huang and Cody Hao Yu and Shiyi Cao and Christos Kozyrakis and Ion Stoica and Joseph E. Gonzalez and Clark Barrett and Ying Sheng},
  title = {{SGLang}: Efficient Execution of Structured Language Model Programs},
  booktitle = {Advances in Neural Information Processing Systems (NeurIPS)},
  year = {2024},
  url = {https://proceedings.nips.cc/paper_files/paper/2024/hash/724be4472168f31ba1c9ac630f15dec8-Abstract-Conference.html}
}

@inproceedings{pensieve,
  author = {Lingfan Yu and Jinkun Lin and Jinyang Li},
  title = {Stateful Large Language Model Serving with {Pensieve}},
  booktitle = {Proceedings of the European Conference on Computer Systems (EuroSys)},
  year = {2025},
  url = {https://doi.org/10.1145/3689031.3696086}
}

@article{workingset,
  author = {Peter J. Denning},
  title = {The Working Set Model for Program Behavior},
  journal = {Communications of the ACM},
  volume = {11}, number = {5}, pages = {323-333},
  doi = {10.1145/363095.363141},
  url = {https://denninginstitute.com/pjd/PUBS/WSModel_1968.pdf},
  year = {1968}
}

@inproceedings{thrashing,
  author = {Peter J. Denning},
  title = {Thrashing: Its Causes and Prevention},
  booktitle = {Proceedings of the AFIPS Fall Joint Computer Conference},
  volume = {33}, number = {1}, pages = {915-922},
  doi = {10.1145/1476589.1476705},
  url = {https://cs.uwaterloo.ca/~brecht/courses/epfl/Possible-Readings/vm-and-gc/thrashing-denning-afips-1968.pdf},
  year = {1968}
}

@misc{storageview,
 author={Talia Q. Chen and Daniel Waddington and Narangerelt Batsoyol and Vijay Chidambaram},
 title={The Storage View Of KV Cache: Characterizing Cache Behavior Across LLM Workloads},
 year={2026}, howpublished={arXiv:2611.10178}, url={https://arxiv.org/abs/2611.10178}}

@misc{tokencakecode,
 author={{TokenCake contributors}}, title={{TokenCake} published implementation},
 year={2026}, howpublished={Source inspection, 15 November 2026},
 url={https://github.com/pku-lemonade/TokenCake}}

@inproceedings{scalesim,
 author={Zaifeng Pan and Yipeng Shen and Zhengding Hu and Zhuang Wang and Aninda Manocha and Zheng Wang and Zhongkai Yu and Yue Guan and Yufei Ding},
 title={{ScaleSim}: Serving Large-Scale Multi-Agent Simulation with Invocation Distance-Based Memory Management},
 booktitle={Proceedings of the 43rd International Conference on Machine Learning},
 series={Proceedings of Machine Learning Research},
 volume={306}, pages={95898-95913}, year={2026},
 url={https://proceedings.mlr.press/v306/pan26k.html}
}

@inproceedings{kvcachewild,
 author={Jiahao Wang and Jinbo Han and Xingda Wei and Sijie Shen and Dingyan Zhang and Chenguang Fang and Rong Chen and Wenyuan Yu and Haibo Chen},
 title={{KVCache} Cache in the Wild: Characterizing and Optimizing {KVCache} Cache at a Large Cloud Provider},
 booktitle={2025 USENIX Annual Technical Conference (USENIX ATC 25)},
 year={2025}, url={https://www.usenix.org/conference/atc25/presentation/wang-jiahao}
}

@misc{kvtether,
 author={Kaihua Fu and Yukun Zhou and Chaokun Chang and Yinghao Yu and Luping Wang and Guodong Yang and Jiuchen Shi and Quan Chen and Wei Wang},
 title={Capture the Lifecycle: {KV} Cache Management in {ReAct} Agents with {KVTether}},
 year={2026}, howpublished={arXiv:2609.39819}, url={https://arxiv.org/abs/2609.39819}}

@misc{fromrequeststosessions,
 author={William Nixon and Muxin Tian and Yunjia Zheng and Haryadi S. Gunawi and Juncheng Yang},
 title={From Requests to Sessions: A Large-Scale Characterization of Human-Driven Agentic Workloads},
 year={2026}, howpublished={\url{https://data.agentic-system.org/pdf/paper/from-requests-to-sessions.pdf}}}

@IEEEtranBSTCTL{IEEEexample:BSTcontrol,
  CTLdash_repeated_names = {no}
}
